\documentclass[review,3p]{elsarticle}

\usepackage{amssymb}
\usepackage{amsmath}
\usepackage{amsthm,bm}
\usepackage{mathrsfs}
\usepackage{caption}
\usepackage{subcaption}
\usepackage{booktabs}
\usepackage{xcolor,hyperref}
\hypersetup{hidelinks}
\usepackage{multirow}
\usepackage{tabularx}
\usepackage{algorithm}
\usepackage{algorithmic}


\newcommand{\dd}{\mathrm{d}}
\newcommand{\RR}{\mathrm{R}}
\newcommand{\NN}{\mathrm{N}}
\newcommand{\CC}{\mathrm{C}}

\newcommand{\eq}{\mathrm{eq}}
\newcommand{\spec}[1]{\left\langle #1\right\rangle_{\omega}}
\newcommand{\phs}[1]{\left\langle #1\right\rangle}
\newcommand{\gal}[1]{\left[\!\left[#1\right]\!\right]}

\journal{Journal of Computational Physics}

\begin{document}

\begin{frontmatter}

\title{Asymptotic-preserving model reduction for nongray phonon transport using proper generalized decomposition with synthetic preconditioning}

\author[label1]{Jia Liu}
\author[label1]{Dingtao Shen}
\author[label1,label3]{Wei Su\corref{cor1}}
\ead{weisu@ust.hk}
\cortext[cor1]{Corresponding author}

\affiliation[label1]{
            organization={Division of Emerging Interdisciplinary Areas},
            addressline={The Hong Kong University of Science and Technology},
            city={Hong Kong SAR},
            country={China}}
\affiliation[label3]{
            organization={Department of Mathematics},
            addressline={The Hong Kong University of Science and Technology},
            city={Hong Kong SAR},
            country={China}}

\begin{abstract}
Nongray phonon transport can simultaneously involve spectral components in different transport regimes, complicating extensions of reduced solvers developed for gray models. We extend our earlier combination of proper generalized decomposition (PGD) and the general synthetic iterative scheme (GSIS) to the steady linearized nongray Callaway model. Space--angle and frequency--polarization separation reduces storage, but retained spectral modes become inconsistent with the evolving scattering source. The joint-update strategy commonly used in PGD and in our gray solver with Knudsen-number parameterization is found to fail in the nongray hydrodynamic limit. We instead introduce three macroscopic modes that follow the evolving source and recover the drifting equilibrium, preserving consistency and the diffusive and hydrodynamic limits. Four synthetic equations accelerate PGD convergence during greedy enrichment, with higher-order corrections evaluated directly from the separated solution. Four graphene configurations spanning ballistic, transitional, diffusive and hydrodynamic regimes achieve root-mean-square temperature errors below $0.3\%$ of the imposed temperature difference with at most 20 greedy modes. For cavity benchmarks with 96 spectral points, PGD is 5--9 times faster than full-order GSIS and reduces peak memory by approximately 42--49\%.
\end{abstract}


\end{frontmatter}

\section{Introduction}\label{sec:introduction}

Phonon transport controls heat conduction in semiconductor devices~\cite{guo2015phonon,zou2001phonon}, thermoelectric materials~\cite{CHEN2012535,zebarjadi2012perspectives} and nanoscale electronics~\cite{pop2006heat,moore2014emerging}, making its prediction important for thermal design~\cite{li2022physics}. When device dimensions approach phonon mean free paths, Fourier's law gives way to kinetic transport described by the phonon Boltzmann transport equation (BTE)~\cite{chen2021non}. The Callaway model~\cite{callaway1959model} distinguishes resistive scattering from momentum-conserving normal scattering. Resolving their frequency dependence captures nongray transport across ballistic, diffusive and hydrodynamic regimes~\cite{guo2017heat,luo2019direct}.

Monte Carlo methods~\cite{mazumder2001monte} avoid a full deterministic phase-space grid, but statistical noise can make small temperature signals costly to resolve. Variance reduction~\cite{peraud2011efficient} alleviates this difficulty by sampling deviations from a known equilibrium. Deterministic discretizations avoid sampling noise but face both collision stiffness and high state dimension.

The unified gas-kinetic scheme (UGKS)~\cite{xu2010unified} and discrete unified gas kinetic scheme (DUGKS)~\cite{guo2013dugks} couple transport and collisions in numerical fluxes, recovering continuum behavior without requiring collision-scale time steps. Phonon DUGKS formulations include dispersion and polarization~\cite{luo2017discrete} and arbitrary temperature differences~\cite{zhang2019discrete}. The unified gas-kinetic wave-particle (UGKWP) method~\cite{liu2025unified} reduces particle work in diffusive regions, with sampling uncertainty remaining in its particle component. The general synthetic iterative scheme (GSIS)~\cite{su2020fast,zeng2026general} accelerates kinetic iterations by solving an auxiliary macroscopic system closed by kinetic high-order terms. It has been extended from rarefied gases to gray~\cite{liu2022fast,LIU2026128510} and nongray phonon transport~\cite{shen2026synthetic}.

The deterministic formulations still resolve position, direction, frequency and polarization, so each kinetic sweep retains substantial storage and computational costs. Reduced-basis and proper orthogonal decomposition (POD) methods~\cite{peng2022reduced,sirovich1987turbulence,berkooz1993proper,buchan2015pod} offer inexpensive reduced solves once a basis is built, but require representative high-fidelity snapshots. Dynamical low-rank approximation (DLRA)~\cite{koch2007dynamical,lubich2014projector,ceruti2022unconventional} evolves factors directly~\cite{einkemmer2018low,peng2020low,hu2022adaptive,einkemmer2025review}, avoiding this training stage; preserving macroscopic limits requires compatible formulations, such as asymptotic-preserving (AP) macro--micro schemes~\cite{einkemmer2021asymptotic}.

For steady problems, proper generalized decomposition (PGD)~\cite{ammar2006new,chinesta2011overview,chinesta2013proper} constructs separated factors by greedy enrichment, avoiding snapshot training at the cost of alternating solves for each new pair. Applications include coupled parametric problems~\cite{courard2016integration,sevilla2020solution,nadal2015real,zou2018nonintrusive,garcia2018algebraic,tsiolakis2022parametric} and neutron and rarefied-gas transport~\cite{dominesey2023reduced,su2025reduced}. Our gray PGD--GSIS formulation~\cite{liu2026propergeneralizeddecompositionsynthetic} combined this reduction with synthetic acceleration. Its Knudsen-number parameterization used joint updates of retained polar factors to follow the evolving source.

The nongray extension must accommodate spectral components in different transport regimes, coupled through low-order moments. Joint spectral updates adjust retained factors within the existing spatial basis. Our tests show that this direct extension of the gray strategy loses accuracy in the hydrodynamic limit, where the drifting equilibrium dominates. The reduced representation must therefore track this equilibrium explicitly as the macroscopic source changes.

To resolve this source-consistency problem, we build on nongray GSIS~\cite{shen2026synthetic} and the established space--angle and frequency--polarization separation. The main advances are:
\begin{enumerate}
\item Three macroscopic modes, reset after each source update, represent both pseudo-temperatures and drift and recover the leading collision-dominated equilibrium. Greedy modes resolve transport corrections.
\item A four-field synthetic system updates both pseudo-temperatures and drift during enrichment. An exact balance for their difference completes the coupling; high-order corrections are evaluated directly from the separated factors at a cost linear in the mode count.
\item An error recursion quantifies how macroscopic resets reduce retained-source mismatch and distinguishes it from greedy-pair error. Fourier analysis and fixed-mesh tests assess convergence and recovery of the diffusive and hydrodynamic limits.
\end{enumerate}
Singular value decompositions (SVDs) assess rank; four graphene benchmarks test accuracy and efficiency.

Section~\ref{sec:governEQ} gives the model and synthetic equations, Section~\ref{sec:PGD} constructs and analyzes the reduced solver, and Section~\ref{sec:numericalExp} presents the numerical results. Section~\ref{sec:conclusion} summarizes the findings. The discontinuous Galerkin (DG) transport and hybridizable discontinuous Galerkin (HDG) synthetic discretizations, rank estimates, iteration analysis and material properties are collected in \ref{app:DG}--\ref{app:graphene}.
\section{Governing equations}\label{sec:governEQ}
The steady linearized Callaway model provides the kinetic equation and four macroscopic balance laws used by the reduced solver.

\subsection{Linearized Callaway model}\label{sec:callaway}

The Callaway model approximates the scattering operator by two relaxation terms associated with resistive (R) and normal (N) processes~\cite{callaway1959model},
\begin{equation}
    \frac{\partial f}{\partial t}
    + \bm{v}\cdot\nabla f
    = \frac{f_\RR^\eq - f}{\tau_\RR(\omega,p,T)}
    + \frac{f_\NN^\eq - f}{\tau_\NN(\omega,p,T)},
    \label{eq:originalBTE_f}
\end{equation}
where $\tau_\RR$ and $\tau_\NN$ are the relaxation times and $\bm v=v\bm\Omega$, with group speed $v=|\partial\omega/\partial\bm k|$ and direction $\bm\Omega=(\cos\theta,\sin\theta)$. The resistive and normal equilibria are the Bose--Einstein and drifted Bose--Einstein distributions,
\begin{equation}
    f_\RR^\eq
    =\frac{1}{\exp\!\left(\hbar\omega/k_\mathrm{B}T_\RR\right)-1},\qquad
    f_\NN^\eq
    =\frac{1}{\exp\!\left[\left(\hbar\omega-\hbar\bm{k}\cdot\bm{u}\right)/k_\mathrm{B}T_\NN\right]-1},
    \label{eq:feq}
\end{equation}
where $\bm k$ is the wave vector. Energy conservation defines the pseudo-temperatures $T_\RR$ and $T_\NN$; quasi-momentum conservation defines the drift velocity $\bm u$. For small deviations from $T_0$, the deviational energy distribution is
\begin{equation}
I(t,\bm x,\omega,p,\theta)
=\hbar\omega\frac{D(\omega,p)}{2\pi}
\left[f-f_\RR^\eq(T_0)\right],
\end{equation}
where $D(\omega,p)$ is the density of states per unit area and frequency. Linearizing Eq.~\eqref{eq:originalBTE_f} about $T_0$ gives
\begin{equation}
    \frac{\partial I}{\partial t}
    +\bm{v}\cdot\nabla I
    =\frac{I_\RR^\eq-I}{\tau_\RR(\omega,p,T_0)}
    +\frac{I_\NN^\eq-I}{\tau_\NN(\omega,p,T_0)},
    \label{eq:linearizedBTE_I}
\end{equation}
with the linearized equilibria
\begin{equation}
    I_\RR^\eq
    =\frac{C_{\omega,p}}{2\pi}\left(T_\RR-T_0\right),\qquad
    I_\NN^\eq
    =\frac{C_{\omega,p}}{2\pi}\left[\left(T_\NN-T_0\right)
    +T_0\frac{\bm{k}\cdot\bm{u}}{\omega}\right],
\label{eq:Ieq}
\end{equation}
where $C_{\omega,p}=\hbar\omega D(\omega,p)\,\partial f_\RR^\eq/\partial T|_{T_0}$ is the modal heat capacity. We write $\spec{\cdot}=\sum_p\int(\cdot)\,\dd\omega$ and $\phs{\cdot}=\sum_p\int\int_0^{2\pi}(\cdot)\,\dd\theta\,\dd\omega$. The conservation constraints
\begin{equation}
\phs{\frac{I_\RR^\eq-I}{\tau_\RR}}=0,\qquad
\phs{\frac{I_\NN^\eq-I}{\tau_\NN}}=0,\qquad
\phs{\frac{\bm k}{\omega}\frac{I_\NN^\eq-I}{\tau_\NN}}=\bm 0
\label{eq:constraints}
\end{equation}
determine $T_\RR$, $T_\NN$ and $\bm u$ as linear functionals of $I$ (Eq.~\eqref{eq:macro_nondim}). The temperature and heat flux are $T-T_0=\phs{I}/C_\mathrm v$ and $\bm q=\phs{\bm vI}$, with $C_\mathrm v=\spec{C_{\omega,p}}$.

\paragraph{Boundary conditions}
Let $\bm n$ be the outward unit normal of the boundary $\partial\mathcal D$ of the computational domain $\mathcal D$. The distribution of the incoming phonons ($\bm\Omega\cdot\bm n<0$) is prescribed as follows.
\begin{itemize}
\item Thermalizing (isothermal) wall at temperature $T_w$: $I=C_{\omega,p}(T_w-T_0)/(2\pi)$.
\item Diffuse adiabatic wall: the incoming phonons are emitted isotropically, separately for each $(\omega,p)$, such that the net normal energy flux of every spectral component vanishes,
\begin{equation}
I(\bm x,\omega,p,\theta)=
\frac{\int_{\bm\Omega'\cdot\bm n>0}(\bm\Omega'\cdot\bm n)\,I(\bm x,\omega,p,\theta')\,\dd\theta'}
{\int_{\bm\Omega'\cdot\bm n<0}|\bm\Omega'\cdot\bm n|\,\dd\theta'},\qquad \bm\Omega\cdot\bm n<0.
\label{eq:diffuseBC}
\end{equation}
\item Periodic boundary with a prescribed temperature jump $\Delta T$ between paired faces: $I(\bm x)=I(\bm x+\bm L)+C_{\omega,p}\Delta T/(2\pi)$, where $\bm L$ is the period.
\item Specular wall: $I(\bm x,\theta)=I(\bm x,\theta')$, where $\bm\Omega'$ is the mirror image of $\bm\Omega$ about the wall.
\end{itemize}

\subsection{Dimensionless form}\label{sec:nondim}
Lengths are scaled by the characteristic length $L_0$ and frequencies by $\omega_\mathrm{ref}=k_\mathrm{B}T_0/\hbar$. The reference heat capacity and the reference velocity are
\begin{equation}
C_\mathrm{ref}=\spec{C_{\omega,p}},\qquad
V_0=\left(\frac{\spec{C_{\omega,p}v^2}}{C_\mathrm{ref}}\right)^{1/2},
\end{equation}
Here $V_0$ is the heat-capacity-weighted root-mean-square group speed. Scaling time by $L_0/V_0$ and temperature by $\Delta T_\mathrm{ref}$ gives the dimensionless variables
\begin{equation}
\begin{gathered}
\bm x\leftarrow\frac{\bm x}{L_0},\quad
v\leftarrow\frac{v}{V_0},\quad
\omega\leftarrow\frac{\omega}{\omega_\mathrm{ref}},\quad
C_{\omega,p}\leftarrow\frac{\omega_\mathrm{ref}C_{\omega,p}}{C_\mathrm{ref}},\quad
T_{(\cdot)}\leftarrow\frac{T_{(\cdot)}-T_0}{\Delta T_\mathrm{ref}},\quad
I\leftarrow\frac{\omega_\mathrm{ref}I}{C_\mathrm{ref}\Delta T_\mathrm{ref}},\\
\bm u\leftarrow\frac{T_0\,\bm u}{\Delta T_\mathrm{ref}V_0},\quad
\bm q\leftarrow\frac{\bm q}{C_\mathrm{ref}\Delta T_\mathrm{ref}V_0},\quad
\xi=\frac{V_0k}{\omega},\quad
\delta_\RR=\frac{L_0}{V_0\tau_\RR},\quad
\delta_\NN=\frac{L_0}{V_0\tau_\NN},
\end{gathered}
\end{equation}
with $\spec{C_{\omega,p}}=\spec{C_{\omega,p}v^2}=1$. The collision frequencies $\delta_\RR$ and $\delta_\NN$ are inverse Knudsen numbers based on $V_0$; individual modes have $\mathrm{Kn}_{\RR,\NN}(\omega,p)=v/\delta_{\RR,\NN}$. With $\delta_\CC=\delta_\RR+\delta_\NN$, the steady equation becomes
\begin{equation}
\delta_\CC I+v\bm\Omega\cdot\nabla I
=\frac{C_{\omega,p}}{2\pi}\left[\delta_\RR T_\RR+\delta_\NN\left(T_\NN+\xi\bm\Omega\cdot\bm u\right)\right],
\label{eq:BTE_nondim}
\end{equation}
where
\begin{equation}
T_\RR=\frac{1}{C_\RR}\phs{\delta_\RR I},\qquad
T_\NN=\frac{1}{C_\NN}\phs{\delta_\NN I},\qquad
\bm u=\frac{2}{C_\xi}\phs{\delta_\NN\xi\bm\Omega I},
\label{eq:macro_nondim}
\end{equation}
\begin{equation}
C_\RR=\spec{C_{\omega,p}\delta_\RR},\qquad
C_\NN=\spec{C_{\omega,p}\delta_\NN},\qquad
C_\xi=\spec{C_{\omega,p}\delta_\NN\xi^2},
\end{equation}
and $T=\phs{I}/C_\mathrm v$, $\bm q=\phs{v\bm\Omega I}$. For fixed $\mathcal W=(T_\RR,T_\NN,u_x,u_y)$, Eq.~\eqref{eq:BTE_nondim} is a linear transport problem at each spectral point.

\subsection{Synthetic macroscopic equations}\label{sec:synthetic}

Source iteration alternates transport solves with kinetic-moment updates of $\mathcal W$ and slows as $\delta_\CC$ increases. GSIS~\cite{su2020fast,liu2022fast,shen2026synthetic} updates $\mathcal W$ through macroscopic balance laws. We extend the system of~\cite{shen2026synthetic} by an exact balance for the pseudo-temperature difference, obtaining four equations with fluxes split into low-order and high-order parts.

\paragraph{Exact balance laws} Define $r=\delta_\RR/\delta_\CC$ and $n=\delta_\NN/\delta_\CC$, with $r+n=1$. Integrating Eq.~\eqref{eq:BTE_nondim} against $1$, $r$ and $n\xi\bm\Omega$ gives
\begin{subequations}
\begin{align}
&\nabla\cdot\bm q=0, && \bm q=\phs{v\bm\Omega I},\label{eq:bal_q}\\
&\sigma_T\left(T_\RR-T_\NN\right)+\nabla\cdot\bm J_\RR=0, && \bm J_\RR=\phs{r v\bm\Omega I},\label{eq:bal_JR}\\
&\sigma_u\bm u+\nabla\cdot\mathsf H_\NN=\bm 0, && \mathsf H_\NN=\phs{n\xi v\bm\Omega\bm\Omega I},\label{eq:bal_H}
\end{align}
\label{eq:balance}
\end{subequations}
with $\sigma_T=\spec{C_{\omega,p}r\delta_\NN}$ and $\sigma_u=\frac12\spec{C_{\omega,p}r\delta_\NN\xi^2}$. These follow from the conservation constraints~\eqref{eq:constraints} and $r\delta_\RR=\delta_\RR-r\delta_\NN$.

\paragraph{Constitutive relations} The steady equation can be rewritten exactly as
\begin{equation}
I=I_\CC^\eq-\frac{v}{\delta_\CC}\bm\Omega\cdot\nabla I,\qquad
I_\CC^\eq=\frac{C_{\omega,p}}{2\pi}\left(rT_\RR+nT_\NN+n\xi\bm\Omega\cdot\bm u\right).
\label{eq:combined}
\end{equation}
Substitution into the balance-law fluxes, with $I_\CC^\eq$ in the gradient term, gives the first-order Chapman--Enskog constitutive relations
\begin{subequations}
\begin{align}
\bm q&=A\bm u-\kappa_\RR\nabla T_\RR-\kappa_\NN\nabla T_\NN+\bm q^\mathrm{H},\\
\bm J_\RR&=A_\RR\bm u-\kappa_{\RR\RR}\nabla T_\RR-\kappa_{\RR\NN}\nabla T_\NN+\bm J_\RR^\mathrm{H},\\
\mathsf H_\NN&=\left(P_\RR T_\RR+P_\NN T_\NN\right)\mathsf I-\mu\left[\nabla\bm u+(\nabla\bm u)^\mathsf{T}+(\nabla\cdot\bm u)\mathsf I\right]+\mathsf H_\NN^\mathrm{H},
\end{align}
\label{eq:constitutive}
\end{subequations}
The coefficients are listed in Table~\ref{tab:coefficients}. The high-order terms (HoT) $\bm q^\mathrm H$, $\bm J_\RR^\mathrm H$ and $\mathsf H_\NN^\mathrm H$ are the kinetic fluxes minus these low-order approximations. In $\kappa_\NN$, the $C_{\omega,p}n$-weighted projection removes the component along $\xi\Omega_x$ and $\xi\Omega_y$, already represented by the drift. This gives the hydrodynamic Chapman--Enskog conductivity as $n\to1$; the remaining flux is retained in $\bm q^\mathrm H$.

Inserting Eq.~\eqref{eq:constitutive} into Eq.~\eqref{eq:balance} gives the synthetic equations
\begin{subequations}
\begin{align}
&\nabla\cdot\left(A\bm u-\kappa_\RR\nabla T_\RR-\kappa_\NN\nabla T_\NN\right)=-\nabla\cdot\bm q^\mathrm H,\\
&\sigma_T\left(T_\RR-T_\NN\right)+\nabla\cdot\left(A_\RR\bm u-\kappa_{\RR\RR}\nabla T_\RR-\kappa_{\RR\NN}\nabla T_\NN\right)=-\nabla\cdot\bm J_\RR^\mathrm H,\\
&\sigma_u\bm u+\nabla\left(P_\RR T_\RR+P_\NN T_\NN\right)-\mu\left[\nabla^2\bm u+2\nabla(\nabla\cdot\bm u)\right]=-\nabla\cdot\mathsf H_\NN^\mathrm H.
\end{align}
\label{eq:synthetic}
\end{subequations}
GSIS evaluates the HoT from the current kinetic state and solves Eq.~\eqref{eq:synthetic} for $\mathcal W$. At convergence the synthetic equations recover the exact balances~\eqref{eq:balance}. As $r\to1$, the energy equation reduces to Fourier diffusion; as $n\to1$, the system approaches the Guyer--Krumhansl equations~\cite{guyer1966solution} for temperature and drift.

\begin{table}[!tb]
    \centering
    \caption{Coefficients of the dimensionless synthetic system~\eqref{eq:synthetic}.}
    \label{tab:coefficients}
    \linespread{1}\small
    \setlength{\tabcolsep}{4pt}
    \renewcommand{\arraystretch}{1.15}
    \begin{tabularx}{\linewidth}{@{}l>{\raggedright\arraybackslash}p{7.3cm}>{\raggedright\arraybackslash}X@{}}
    \toprule
    Symbol & Definition & Meaning \\
    \midrule
    $A$ & $\frac12\spec{C_{\omega,p}\,n\,v\xi}$ & heat flux carried by the drift \\
    $A_\RR$, $P_\RR$ & $\frac12\spec{C_{\omega,p}\,rn\,v\xi}$ & drift contribution to $\bm J_\RR$; pressure coefficient of $T_\RR$ \\
    $P_\NN$ & $\frac12\spec{C_{\omega,p}\,n^2\,v\xi}$ & pressure coefficient of $T_\NN$ \\
    $\kappa_\RR$ & $\frac12\spec{C_{\omega,p}\,r\,v^2/\delta_\CC}$ & conductivity associated with $T_\RR$ \\
    $\kappa_\NN$ & $\frac12\spec{C_{\omega,p}\,n\,v^2/\delta_\CC}-\frac12\dfrac{\spec{C_{\omega,p}nv\xi}}{\spec{C_{\omega,p}n\xi^2}}\spec{C_{\omega,p}\,n\,v\xi/\delta_\CC}$ & conductivity associated with $T_\NN$ (drift component removed) \\[2pt]
    $\kappa_{\RR\RR}$, $\kappa_{\RR\NN}$ & $\frac12\spec{C_{\omega,p}\,r^2\,v^2/\delta_\CC}$, $\frac12\spec{C_{\omega,p}\,rn\,v^2/\delta_\CC}$ & conductivities in $\bm J_\RR$ \\
    $\sigma_T$ & $\spec{C_{\omega,p}\,r\,\delta_\NN}$ & exchange between $T_\RR$ and $T_\NN$ \\
    $\sigma_u$ & $\frac12\spec{C_{\omega,p}\,r\,\delta_\NN\,\xi^2}$ & momentum dissipation by resistive scattering \\
    $\mu$ & $\frac18\spec{C_{\omega,p}\,n^2\,v^2\xi^2/\delta_\CC}$ & phonon viscosity \\
    \bottomrule
    \end{tabularx}
\end{table}

\section{Proper generalized decomposition with synthetic preconditioning}\label{sec:PGD}
The construction separates the equilibrium carried by three macroscopic modes from the correction built by greedy enrichment. Alternating transport and spectral solves are interleaved with synthetic source updates.
\subsection{Separated representation}\label{sec:separated}
PGD seeks an \textit{a priori} low-rank approximation of the solution of Eq.~\eqref{eq:BTE_nondim} in the separated form
\begin{equation}
I\left(\bm{x},\theta,\omega,p\right)\approx I_m=\sum_{r=1}^mX_r\left(\bm{x},\theta\right)W_r\left(\omega,p\right),
\label{eq:separatedForm}
\end{equation}
where $X_r$ and $W_r$ are space--angle and frequency--polarization modes. Three macroscopic pairs are prescribed (Section~\ref{sec:macro}); subsequent pairs are computed greedily (Section~\ref{sec:greedy}). Keeping position and direction together preserves the inflow structure, as in the gray formulation~\cite{liu2026propergeneralizeddecompositionsynthetic}. The transport operator depends on the spectral variables through $\delta_\CC$ and $v$, giving a gray transport problem for $X_r$ and an algebraic problem for $W_r$.

Every moment of the separated distribution factorizes into angular moments of $X_r$ and spectral moments of $W_r$. With the spatial modes
\begin{equation}
Y_r(\bm x)=\int_0^{2\pi}X_r\,\dd\theta,\qquad
\bm Z_r(\bm x)=\int_0^{2\pi}\bm\Omega X_r\,\dd\theta,
\label{eq:spatialModes}
\end{equation}
and the spectral weights
\begin{equation}
\begin{gathered}
\mathsf T_{\RR,r}=\frac{1}{C_\RR}\spec{\delta_\RR W_r},\quad
\mathsf T_{\NN,r}=\frac{1}{C_\NN}\spec{\delta_\NN W_r},\quad
\mathsf U_r=\frac{2}{C_\xi}\spec{\delta_\NN\xi W_r},\\
\mathsf T_r=\frac{1}{C_\mathrm v}\spec{W_r},\quad
\mathsf Q_r=\spec{vW_r},
\end{gathered}
\label{eq:macroModes_coef}
\end{equation}
the moments of $I_m$ are
\begin{equation}
T_\RR^\star=\sum_{r=1}^mY_r\mathsf T_{\RR,r},\quad
T_\NN^\star=\sum_{r=1}^mY_r\mathsf T_{\NN,r},\quad
\bm u^\star=\sum_{r=1}^m\bm Z_r\mathsf U_r,\quad
T^\star=\sum_{r=1}^mY_r\mathsf T_r,\quad
\bm q^\star=\sum_{r=1}^m\bm Z_r\mathsf Q_r.
\label{eq:macroModes}
\end{equation}
The superscript $\star$ denotes kinetic moments, distinguished from the synthetic source variables $\mathcal W$. The required fluxes are
\begin{equation}
\bm J_\RR^\star=\sum_{r=1}^m\spec{rvW_r}\bm Z_r,\qquad
\mathsf H_\NN^\star=\sum_{r=1}^m\spec{n\xi vW_r}\int_0^{2\pi}\bm\Omega\bm\Omega X_r\,\dd\theta,
\label{eq:HoTmoments}
\end{equation}
All moments therefore cost $\mathcal O(m(N_xN_\Omega+N_{\omega p}))$, where $N_x$, $N_\Omega$ and $N_{\omega p}=N_\omega N_p$ count the spatial, angular and spectral degrees of freedom.

\subsection{Macroscopic modes}\label{sec:macro}
The right-hand side of Eq.~\eqref{eq:BTE_nondim},
\begin{equation}
S(\bm x,\theta,\omega,p)=\frac{C_{\omega,p}}{2\pi}\left[\delta_\RR T_\RR(\bm x)+\delta_\NN\left(T_\NN(\bm x)+\xi\bm\Omega\cdot\bm u(\bm x)\right)\right],
\label{eq:source}
\end{equation}
is itself a sum of three separated products. We use it to define the first three pairs of Eq.~\eqref{eq:separatedForm}:
\begin{equation}
X_1=T_\RR(\bm x),\quad X_2=T_\NN(\bm x),\quad X_3=\bm\Omega\cdot\bm u(\bm x),\qquad
\left(W_1,W_2,W_3\right)=\frac{C_{\omega,p}}{2\pi\left(\delta_\CC+v/\ell\right)}\left(\delta_\RR,\ \delta_\NN,\ \delta_\NN\xi\right),
\label{eq:macroModesDef}
\end{equation}
so that
\begin{equation}
\sum_{r=1}^3X_rW_r=\frac{S}{\delta_\CC+v/\ell}.
\label{eq:macroPart}
\end{equation}
These macroscopic modes follow the local source without a transport solve. Their sum approaches $I_\CC^\eq=S/\delta_\CC$ in the collision-dominated limit and vanishes in the ballistic limit. We use $\ell=1$, corresponding to $L_0$. Each source update resets the spatial factors; the spectral factors remain fixed. Their angular moments and projections follow directly from $T_\RR$, $T_\NN$ and $\bm u$. The remaining $M$ greedy pairs represent transport and boundary corrections, giving $M+3$ pairs in total.

\subsection{Alternating solves for a new greedy mode}\label{sec:greedy}
For the new pair $(X_m,W_m)$, $m\ge4$, all retained pairs are known. During an alternating solve, $\mathcal W$ and its macroscopic modes are fixed, and the kinetic equation has the source~\eqref{eq:source}. Synthetic updates between these solves are described in Section~\ref{sec:GSIS}. The pair satisfies the Galerkin condition
\begin{equation}
\gal{X^*W^*,\ \delta_\CC X_mW_m+vW_m\bm\Omega\cdot\nabla X_m}
=\gal{X^*W^*,\ S-\sum_{r=1}^{m-1}\left(\delta_\CC X_rW_r+vW_r\bm\Omega\cdot\nabla X_r\right)}+\mathcal B(X^*W^*)
\label{eq:PGD_formala}
\end{equation}
for all test functions of the form $X^*W^*$ with $X^*=X_m$ or $W^*=W_m$, where
\begin{equation*}
\gal{f,g}=\sum_p\int\int_{\mathcal D}\int_0^{2\pi}fg\,\dd\theta\,\dd\bm x\,\dd\omega .
\end{equation*}
The transport term uses the upwind DG form (\ref{app:DG}). Interior, periodic and specular traces come from the corresponding mode; on thermalizing and diffuse walls, the incoming intensity $I_w$ is imposed on the complete distribution. Its boundary load is
\begin{equation}
\mathcal B(X^*W^*)=\sum_p\int\int_{\partial\mathcal D}\int_{\bm\Omega\cdot\bm n<0}|\bm\Omega\cdot\bm n|\,v\,X^*W^*I_w\,\dd\theta\,\dd s\,\dd\omega .
\label{eq:boundaryLoad}
\end{equation}
Here $I_w=C_{\omega,p}T_w/(2\pi)$ on thermalizing walls and $C_{\omega,p}\Delta T/(2\pi)$ for a periodic temperature jump. Diffuse-wall data follow Eq.~\eqref{eq:diffuseBC} evaluated with the current separated state. Applying wall data to the sum avoids assigning separate boundary conditions to its factors.

Equation~\eqref{eq:PGD_formala} is nonlinear in $(X_m,W_m)$ and is solved by an alternating-direction fixed-point iteration, in which $W_m$ and $X_m$ are computed in turn.

\subsubsection{Frequency--polarization problem}
For given $X_m$, taking $X^*=X_m$ in Eq.~\eqref{eq:PGD_formala} gives, for every $(\omega,p)$,
\begin{equation}
\left(\delta_\CC\alpha_{mm}+v\beta_{mm}\right)W_m
=\frac{C_{\omega,p}}{2\pi}\left[\delta_\RR g^\RR_m+\delta_\NN\left(g^\NN_m+\xi g^u_m\right)\right]+v\,b_m
-\sum_{r=1}^{m-1}\left(\delta_\CC\alpha_{mr}+v\beta_{mr}\right)W_r,
\label{eq:frequencyMode}
\end{equation}
where
\begin{equation}
\alpha_{\ell r}=\int_{\mathcal D}\int_0^{2\pi}X_\ell X_r\,\dd\theta\,\dd\bm x,\qquad
\beta_{\ell r}=\int_{\mathcal D}\int_0^{2\pi}X_\ell\,\bm\Omega\cdot\nabla X_r\,\dd\theta\,\dd\bm x,
\label{eq:alphabeta}
\end{equation}
\begin{equation}
g^\RR_\ell=\int_{\mathcal D}Y_\ell T_\RR\,\dd\bm x,\qquad
g^\NN_\ell=\int_{\mathcal D}Y_\ell T_\NN\,\dd\bm x,\qquad
g^u_\ell=\int_{\mathcal D}\bm Z_\ell\cdot\bm u\,\dd\bm x,
\label{eq:gcoef}
\end{equation}
and $b_\ell(\omega,p)=\int_{\partial\mathcal D}\int_{\bm\Omega\cdot\bm n<0}|\bm\Omega\cdot\bm n|X_\ell I_w\,\dd\theta\,\dd s$. The coefficient $\beta_{\ell r}$ uses the upwind DG form. Once these coefficients are available, the spectral solve costs $\mathcal O(mN_{\omega p})$.

\subsubsection{Space--angle problem}
For given $W_m$, taking $W^*=W_m$ in Eq.~\eqref{eq:PGD_formala} gives the boundary value problem
\begin{equation}
\hat\alpha_{mm}X_m+\hat\beta_{mm}\bm\Omega\cdot\nabla X_m
=\hat s_\RR T_\RR+\hat s_\NN T_\NN+\hat s_u\bm\Omega\cdot\bm u
-\sum_{r=1}^{m-1}\left(\hat\alpha_{mr}X_r+\hat\beta_{mr}\bm\Omega\cdot\nabla X_r\right),
\label{eq:spaceMode}
\end{equation}
with
\begin{equation}
\begin{gathered}
\hat\alpha_{mr}=\spec{\delta_\CC W_mW_r},\qquad
\hat\beta_{mr}=\spec{vW_mW_r},\\
\hat s_\RR=\spec{\frac{C_{\omega,p}}{2\pi}\delta_\RR W_m},\qquad
\hat s_\NN=\spec{\frac{C_{\omega,p}}{2\pi}\delta_\NN W_m},\qquad
\hat s_u=\spec{\frac{C_{\omega,p}}{2\pi}\delta_\NN\xi W_m}.
\end{gathered}
\end{equation}
On walls, the inflow flux is replaced by $\spec{vW_mI_w}$. We solve Eq.~\eqref{eq:spaceMode} by upwind DG sweeps. Periodic, specular and diffuse boundaries require repeated sweeps, stopped when the relative changes of the cell averages of $Y_m$ and $\bm Z_m$ fall below $tol_\mathrm{sw}$ or after $N_\mathrm{sw}$ sweeps.

After each space--angle solve the modes are normalized, $X_m\leftarrow X_m/\|X_m\|$ and $W_m\leftarrow\|X_m\|W_m$ (and correspondingly $Y_m$, $\bm Z_m$), where $\|\cdot\|$ is the $L^2$ norm over $\mathcal D\times[0,2\pi)$.

\subsection{Synthetic update of the macroscopic source}\label{sec:GSIS}
Every $N_\mathrm g$ alternating steps ($N_\mathrm g=2$ here), Eqs.~\eqref{eq:macroModes} and~\eqref{eq:HoTmoments} give the kinetic moments and fluxes of $I_m$. With these HoT, the synthetic system determines the correction $\delta\mathcal W$ to $\mathcal W^\star$:
\begin{subequations}
\begin{align}
&\nabla\cdot\left(A\delta\bm u-\kappa_\RR\nabla\delta T_\RR-\kappa_\NN\nabla\delta T_\NN\right)=-\nabla\cdot\bm q^\star,\\
&\sigma_T\left(\delta T_\RR-\delta T_\NN\right)+\nabla\cdot\left(A_\RR\delta\bm u-\kappa_{\RR\RR}\nabla\delta T_\RR-\kappa_{\RR\NN}\nabla\delta T_\NN\right)=-\sigma_T\left(T_\RR^\star-T_\NN^\star\right)-\nabla\cdot\bm J_\RR^\star,\\
&\sigma_u\delta\bm u+\nabla\left(P_\RR\delta T_\RR+P_\NN\delta T_\NN\right)-\mu\left[\nabla^2\delta\bm u+2\nabla(\nabla\cdot\delta\bm u)\right]=-\sigma_u\bm u^\star-\nabla\cdot\mathsf H_\NN^\star,
\end{align}
\label{eq:GSIS_increment}
\end{subequations}
and the source is updated as
\begin{equation}
\mathcal W\leftarrow\mathcal W^\star+\varpi\,\delta\mathcal W,
\label{eq:GSIS_update}
\end{equation}
with $0<\varpi\le1$ ($\varpi=1$ here), followed by resetting the macroscopic modes through Eq.~\eqref{eq:macroModesDef}. The right-hand sides are the kinetic balance residuals, so the correction vanishes at convergence. HDG discretization~\cite{cockburn2009unified} uses half-range kinetic wall fluxes (\ref{app:HDG}); the global trace matrix is independent of the modes and is factorized once.

A final synthetic update is made if the last alternating step had none. Source refresh and macroscopic-mode reset are always performed together, so each enrichment step ends with a consistent leading equilibrium. The choice of $N_\mathrm g$ is examined in Section~\ref{sec:jointupdate}.

\subsection{Source consistency and joint spectral updates}\label{sec:update}
Retained greedy pairs were computed for earlier sources. If they also carry the equilibrium, later synthetic updates leave a large inconsistency that subsequent pairs must correct. The macroscopic modes keep the leading equilibrium at the current source, leaving the greedy modes to represent the smaller transport correction.

This distinction is important because Eq.~\eqref{eq:GSIS_increment} reads angular moments of degree zero to two. Stale content enters $\mathcal W^\star$ directly and can be amplified by $\mathcal O(1/\mathrm{Kn})$ in the macroscopic balances. In the gray model, the bulk synthetic system reads third-order moments weighted by $\mathrm{Kn}$~\cite{liu2026propergeneralizeddecompositionsynthetic}. That closure is unavailable here: the spectral first-moment balances contain $\delta_\CC(\omega,p)$ times the modal heat flux, whose sum cannot be expressed through $\bm q$ alone.

For comparison, we also update all spectral factors jointly after each source refresh, without macroscopic modes. Fixing $X_1,\ldots,X_m$ gives the $m\times m$ system
\begin{equation}
\sum_{r=1}^m\left(\delta_\CC\alpha_{\ell r}+v\beta_{\ell r}\right)W_r
=\frac{C_{\omega,p}}{2\pi}\left[\delta_\RR g^\RR_\ell+\delta_\NN\left(g^\NN_\ell+\xi g^u_\ell\right)\right]+v\,b_\ell,\qquad\ell=1,\ldots,m,
\label{eq:updateW_r}
\end{equation}
with coefficients from Eqs.~\eqref{eq:alphabeta} and~\eqref{eq:gcoef} and current wall data in $b_\ell$. This standard PGD correction~\cite{nouy2010priori,su2025reduced,liu2026propergeneralizeddecompositionsynthetic} costs $\mathcal O(m^3N_{\omega p})$ and gives the Galerkin solution for the current source on the retained spatial basis. Its equilibrium accuracy is therefore limited by that basis. Macroscopic modes recover the limiting equilibrium directly; Section~\ref{sec:APtest} compares the two treatments.

\subsection{Stopping criteria and algorithm}\label{sec:algorithm}
The inner (alternating-direction) iteration for the $m$-th mode monitors the amplitudes of the mode in the macroscopic variables,
\begin{equation}
\mathcal A_m=\left(\|Y_m\|\,|\mathsf T_{\RR,m}|,\ \|Y_m\|\,|\mathsf T_{\NN,m}|,\ \|Z_{m,x}\|\,|\mathsf U_m|,\ \|Z_{m,y}\|\,|\mathsf U_m|\right),
\end{equation}
and stops when
\begin{equation}
res=\max_{k}\frac{\left|\mathcal A_{m,k}^{(itr)}-\mathcal A_{m,k}^{(itr-1)}\right|}{\mathcal A_{m,k}^{(itr)}}<tol_\mathrm{in}
\end{equation}
and the sweep residual of the space--angle problem is below $tol_\mathrm{sw}$, or when $N_\mathrm{in}$ inner iterations have been performed.

After the final source refresh of each enrichment step, we evaluate $T_m^\star$ and $\bm q_m^\star$ and their relative change,
\begin{equation}
res_\mathrm{en}=\left(\frac{\|T^\star_m-T^\star_{m-1}\|^2+\|\bm q^\star_m-\bm q^\star_{m-1}\|^2}{\|T^\star_m\|^2+\|\bm q^\star_m\|^2}\right)^{1/2},
\label{eq:res_en}
\end{equation}
using the $L^2$ norm over $\mathcal D$. This residual measures both the new greedy contribution and the change of the macroscopic fields, rather than only the newest pair~\cite{chinesta2011overview}. Enrichment stops after two consecutive steps with $res_\mathrm{en}<tol_\mathrm{en}$, or at $M_\mathrm{max}$ greedy modes. Algorithm~\ref{alg:PGD_algorithm} summarizes the procedure.

\begin{algorithm}[!tb]
\caption{PGD with macroscopic modes and synthetic preconditioning for the steady Callaway model}
\label{alg:PGD_algorithm}
\begin{algorithmic}[1]
\REQUIRE $M_\mathrm{max}$, $tol_\mathrm{en}$, $N_\mathrm{in}$, $N_\mathrm g$, $tol_\mathrm{in}$, $N_\mathrm{sw}$, $tol_\mathrm{sw}$, $\varpi$, $\ell$
\ENSURE modes $\{X_r,W_r\}_{r=1}^{M+3}$ with $M\le M_\mathrm{max}$, and macroscopic fields $\mathcal W$
\STATE $\mathcal W\leftarrow\bm 0$; factorize the global HDG trace matrix of Eq.~\eqref{eq:GSIS_increment}; set the macroscopic modes $r=1,2,3$ by Eq.~\eqref{eq:macroModesDef}
\FOR{$m=4,\ldots,M_\mathrm{max}+3$}
\STATE Initialize $X_m$ (a normalized constant); compute $\alpha_{mr}$, $\beta_{mr}$, $g_m$, $b_m$
\FOR{$itr=1,\ldots,N_\mathrm{in}$}
\STATE Solve Eq.~\eqref{eq:frequencyMode} for $W_m$ with the current $\mathcal W$
\STATE Solve Eq.~\eqref{eq:spaceMode} for $X_m$ by DG sweeps (at most $N_\mathrm{sw}$)
\STATE Normalize $X_m$, $Y_m$, $\bm Z_m$ and rescale $W_m$
\IF{$itr$ is a multiple of $N_\mathrm g$}
\STATE Evaluate $\mathcal W^\star$, $\bm q^\star$, $\bm J_\RR^\star$, $\mathsf H_\NN^\star$ from $I_m$ by Eqs.~\eqref{eq:macroModes} and~\eqref{eq:HoTmoments}
\STATE Solve Eq.~\eqref{eq:GSIS_increment} for $\delta\mathcal W$; update $\mathcal W\leftarrow\mathcal W^\star+\varpi\delta\mathcal W$; reset $X_1$, $X_2$, $X_3$ by Eq.~\eqref{eq:macroModesDef}
\ENDIF
\STATE Recompute $\alpha_{mr}$, $\beta_{mr}$, $g_m$, $b_m$
\STATE Compute $res$; \textbf{if} $res<tol_\mathrm{in}$ and the sweep residual $<tol_\mathrm{sw}$ \textbf{then} exit the inner loop
\ENDFOR
\STATE \textbf{if} the last inner iteration made no synthetic update \textbf{then} make one (evaluate the moments of $I_m$, solve Eq.~\eqref{eq:GSIS_increment}, update $\mathcal W$ and reset $X_1$, $X_2$, $X_3$)
\STATE Compute $res_\mathrm{en}$ by Eq.~\eqref{eq:res_en}; \textbf{if} $res_\mathrm{en}<tol_\mathrm{en}$ in this and the previous step \textbf{then} set $M=m-3$ and exit the enrichment loop
\ENDFOR
\STATE Output $T^\star$ and $\bm q^\star$ of $I_{M+3}$ by Eq.~\eqref{eq:macroModes}
\end{algorithmic}
\end{algorithm}

\subsection{Computational complexity}\label{sec:complexity}
Let $N_\mathrm{el}$ and $K$ be the element count and basis size, so $N_x=N_\mathrm{el}K$. A full-order iteration requires $N_{\omega p}$ gray sweeps of cost $\mathcal O(N_\mathrm{el}K^2N_\Omega)$ each and $\mathcal O(N_xN_\Omega N_{\omega p})$ storage. At rank $m$, a PGD inner iteration uses at most $N_\mathrm{sw}$ sweeps, costing $\mathcal O(N_\mathrm{el}K^3N_\Omega)$ each with local factorization, coefficient assembly of cost $\mathcal O((m+K)N_xN_\Omega)$ and a spectral solve of cost $\mathcal O(mN_{\omega p})$. Storage is $\mathcal O(MN_xN_\Omega+(M+3)N_{\omega p})$: greedy space--angle fields are stored, while macroscopic angular factors follow from their fields (\ref{app:DG}). The transport work scales with $MN_\mathrm{in}N_\mathrm{sw}$ rather than $N_\mathrm{it}N_{\omega p}$ for $N_\mathrm{it}$ full-order iterations, with up to $M\lceil N_\mathrm{in}/N_\mathrm g\rceil$ prefactorized synthetic solves. PGD is most economical when $M\ll N_{\omega p}$.

\subsection{Asymptotic-preserving property}\label{sec:AP}
The AP property requires a consistent macroscopic limit on a fixed discretization at bounded cost. In the diffusive limit, the upwind DG discretization is consistent for polynomial degree $k\ge1$ and isotropic incoming boundary data~\cite{guermond2010asymptotic}. The macroscopic modes preserve this limit through three properties, derived in \ref{app:macro_limits}.

First, the synthetic residuals vanish at convergence, retaining the fixed point of the kinetic discretization.

Second, the macroscopic part~\eqref{eq:macroPart} equals $I_\CC^\eq+\mathcal O(\mathrm{Kn})$ for the current $\mathcal W$ and carries the drift contribution to heat flux. The $\mathcal O(\mathrm{Kn})$ greedy remainder supplies the remaining transport correction; away from the walls its leading separation rank is at most three (Eq.~\eqref{eq:AP_G}).

Third, resetting the macroscopic modes reduces source mismatch from $\mathcal O(\Delta\mathcal W)$ to $\mathcal O(\mathrm{Kn}\,\Delta\mathcal W)$. Transport sweeps, algebraic spectral solves and synthetic acceleration keep the enrichment cost bounded as $\mathrm{Kn}\to0$.

In the hydrodynamic scaling $\delta_\NN=\mathcal O(1/\mathrm{Kn}_\NN)$ and $\delta_\RR=\mathcal O(\mathrm{Kn}_\NN)$, the synthetic system tends to the Guyer--Krumhansl equations with fixed $\ell_\mathrm{GK}=(\mu/\sigma_u)^{1/2}$. The second and third macroscopic modes recover the drifting equilibrium. This is crucial because the momentum balance amplifies drift-representation errors by $\mathcal O(1/\mathrm{Kn}_\NN)$; the third mode carries that drift directly. In the ballistic limit, the macroscopic contribution vanishes.

\subsection{Convergence estimate}\label{sec:fourier}
The error recursion~\eqref{eq:F_rec} separates source convergence from the accuracy of the greedy representation (\ref{app:enrichment_recursion}). Let $r_\varepsilon$ be the smallest rank approximating $G=I-\sum_{r=1}^3X_rW_r$ to an error below $\varepsilon\|I\|$. With one synthetic update per enrichment and exact frozen-source solves, the required mode count is estimated by
\begin{equation}
M(\varepsilon)\approx\max\left\{N_\mathrm{GSIS}(\varepsilon),\,r_\varepsilon\right\}:
\label{eq:F_M}
\end{equation}
source convergence controls the count when $\rho_\mathrm{GSIS}$ is close to one, and the rank controls it elsewhere. Here $N_\mathrm{GSIS}$ is the GSIS iteration count and $\rho_\mathrm{GSIS}$ its error-operator spectral radius~\cite{liu2026propergeneralizeddecompositionsynthetic}. Performing up to $N_\mathrm{in}/N_\mathrm g$ updates per enrichment replaces the source factor by roughly $\rho_\mathrm{GSIS}^{N_\mathrm{in}/N_\mathrm g}$, giving $M(\varepsilon)\approx\max\{N_\mathrm gN_\mathrm{GSIS}(\varepsilon)/N_\mathrm{in},r_\varepsilon\}$. This reduces the source-iteration cost within each enrichment step.

We evaluate this mechanism by Fourier analysis~\cite{su2020fast} of a periodic mode $\exp(\mathrm i\zeta x)$ (\ref{app:fourier_operators}). Source iteration and GSIS have $4\times4$ error matrices, with spectral radii $\rho_\mathrm{SI}$ and $\rho_\mathrm{GSIS}$, depending on the physical wavenumber $k=\zeta/L_0$. The idealized PGD iteration uses a best rank-one approximation of the remainder after each of five synthetic updates per greedy mode, isolating synthetic acceleration from the finite alternating solves. Its relative temperature-amplitude error is $\hat e_T$; Section~\ref{sec:fourierTest} compares these predictions with the computations.

\section{Numerical results}\label{sec:numericalExp}

\subsection{Problem setup}\label{sec:setup}
We consider suspended graphene with longitudinal (LA), transverse (TA) and flexural (ZA) acoustic branches and the dispersion and scattering models of~\cite{guo2017heat,luo2019direct,liu2022fast,shen2026synthetic} (\ref{app:graphene}). At $300$~K, each branch uses $N_\omega=8$ Gauss--Legendre points ($N_{\omega p}=24$), with $N_\Omega=80$ uniform angles and $P^3$ DG elements. The low-rank and cost studies (Sections~\ref{sec:lowrank} and~\ref{sec:cost}) and the $30$~K runs use the regularized ZA dispersion to obtain convergent spectral moments.

The four configurations below use dimensionless coordinates and temperatures. They are computed at $L_0=1$~nm, $1~\mu$m and $1$~mm, covering ballistic, transitional and diffusive transport. The hydrodynamic runs use $T_0=30$~K, $N_\omega=16$ ($N_{\omega p}=48$) and $L_0=30~\mu$m, or $150~\mu$m for the channel (P), whose width is $0.2L_0$.
\begin{itemize}
\item[(T)] Square cavity $[0,1]^2$ (200 triangles): thermalizing walls with $T_w=0.1$ on the top and $T_w=-0.1$ on the other three sides.
\item[(C)] Cross-plane conduction in $[0,1]\times[0,0.2]$ (80 triangles): thermalizing walls with $T_w=0.1$ (right) and $T_w=-0.1$ (left), periodic top and bottom boundaries.
\item[(P)] Poiseuille-type flow in $[0,1]\times[0,0.2]$ (80 triangles): diffuse adiabatic top and bottom walls, periodic left and right boundaries with a temperature jump $\Delta T=0.2$.
\item[(H)] Square $[0,1]^2$ with a circular hole of radius $0.2$ at its centre (484 triangles): thermalizing walls with $T_w=0.1$ (right) and $T_w=-0.1$ (left), diffuse adiabatic top and bottom walls and hole.
\end{itemize}
\paragraph{Reference solution and error measures} The reference is full-order GSIS on the same discretization, stopped when the relative change of the macroscopic fields falls below $tol=10^{-5}$. Its difference from a converged reference is at most $0.0015\%$ in temperature and $0.0093\%$ in streamwise heat flux. We define
$e_T=\|T_\mathrm{PGD}-T_\mathrm{full}\|/(\Delta T\,|\mathcal D|^{1/2})$,
with the $L^2$ norm over $\mathcal D$ and imposed difference $\Delta T=0.2$, and
$e_{\bm q}=\|\bm q_\mathrm{PGD}-\bm q_\mathrm{full}\|/\|\bm q_\mathrm{full}\|$.
The main plotted error $e$ is $e_T$, or the streamwise error $e_{q_x}$ for channel (P), whose mean temperature is removed. The relative distribution error $e_I$ uses the PGD norm $\|I\|^2=\sum_p\int\int_{\mathcal D}\int_0^{2\pi}I^2\,\dd\theta\,\dd\bm x\,\dd\omega$; its null component $C_{\omega,p}/(2\pi)$ is removed for case (P).

\paragraph{Solver settings} We use $tol_\mathrm{en}=10^{-3}$, $M_\mathrm{max}=20$, $N_\mathrm{in}=10$, $N_\mathrm g=2$, $tol_\mathrm{in}=10^{-3}$, $N_\mathrm{sw}=5$, $tol_\mathrm{sw}=10^{-3}$, $\varpi=1$ and $\ell=1$. Fixed-mode comparisons disable the enrichment stopping criterion and compute 20 greedy modes; the trajectories coincide up to the automatic stopping point.

\begin{figure}[!tb]
\centering
\includegraphics[width=\textwidth]{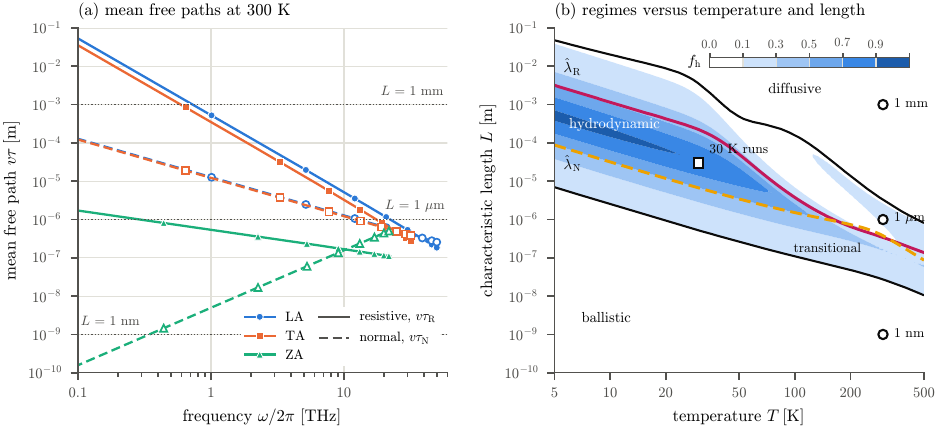}
\caption{Graphene mean free paths and transport regimes. (a) Resistive (solid, filled markers) and normal (dashed, open markers) mean free paths at $300$~K; markers: eight quadrature nodes per branch; dotted: $L=1$~nm, $1~\mu$m and $1$~mm. (b) Hydrodynamic fraction $f_\mathrm h$ over temperature and length. Black contours: $f_\mathrm b=0.9$ (lower), $f_\mathrm d=0.9$ (upper); magenta and orange: medians $\hat\lambda_\RR$ and $\hat\lambda_\NN$. Circles mark the $300$~K benchmarks; the square marks the $30$~K, $30~\mu$m run.}
\label{fig:knudsen}
\end{figure}

\paragraph{Transport regimes} The modal Knudsen numbers are $\mathrm{Kn}_{\RR,\NN}=v\tau_{\RR,\NN}/L$. We classify modes as ballistic when both are at least one, hydrodynamic when $\mathrm{Kn}_\NN<1\le\mathrm{Kn}_\RR$, and diffusive when $\mathrm{Kn}_\RR<1$. The heat-capacity fractions $f_\mathrm b$, $f_\mathrm h$ and $f_\mathrm d$ characterize the spectrum (Fig.~\ref{fig:knudsen}); a fraction above 0.9 defines the corresponding regime, with the remaining spectra called transitional. At $300$~K the three lengths give $f_\mathrm b=0.99$, $(f_\mathrm b,f_\mathrm h,f_\mathrm d)=(0.13,0.13,0.75)$ and $f_\mathrm d=1.00$. At $30$~K and $30~\mu$m the fractions are $(0.08,0.89,0.03)$, so the nominally hydrodynamic spectrum still contains ballistic modes. A representative Knudsen number is $\widehat{\mathrm{Kn}}_{\RR,\NN}=\hat\lambda_{\RR,\NN}/L$, with heat-capacity-weighted medians $\hat\lambda_\RR=0.34~\mu$m and $\hat\lambda_\NN=0.38~\mu$m at $300$~K.

\subsection{Low-rank structure of the full-order solution}\label{sec:lowrank}
The full-order solutions are compressible in the chosen separation. We arrange each distribution as a space--angle by frequency--polarization matrix and compute its SVD in the PGD inner product. Table~\ref{tab:svd} gives the smallest truncated rank for which the macroscopic error $e$ falls below $0.1\%$ and $0.01\%$. The diffusive distribution is dominated by a rank-one temperature contribution; the channel heat flux requires additional modes because it resides in the small anisotropic part. The $0.01\%$ threshold requires 3--4 modes in ballistic cases and 5--11 in transitional and hydrodynamic cases. Refining $N_\omega$ from 8 to 32 changes the required ranks by at most two.

This rank structure follows from the optical depth (\ref{app:lowrank}). Dividing the kinetic equation by $v$ gives spectral coefficients $a_\RR=\delta_\RR/v$, $a_\NN=\delta_\NN/v$ and $\xi$. For fixed macroscopic fields, the characteristic solution is
\begin{equation}
I=C_{\omega,p}\left[E_b(a_\CC)+a_\RR E_\RR(a_\CC)+a_\NN E_\NN(a_\CC)+a_\NN\xi\,E_u(a_\CC)\right],\qquad a_\CC=a_\RR+a_\NN,
\label{eq:lr_char}
\end{equation}
The functions $E$ depend on the spectrum through $e^{-as}$ along the path length $s$. The optical-depth range therefore controls the rank as the spectral grid is refined. The ballistic limit is rank one, the first diffusive correction adds a second mode, and the transitional singular values decay geometrically~\cite{beckermann2017singular}. The detailed estimates and SVD comparisons are given in \ref{app:lowrank}.

\begin{table}[!tb]
\centering
\caption{Truncated-SVD ranks for errors below $0.1\%$ and $0.01\%$, listed as ordered pairs; $N_{\omega p}=24$. $^\dagger$: $30$~K runs with $N_{\omega p}=48$.}
\label{tab:svd}
\linespread{1}\small
\setlength{\tabcolsep}{8pt}
\renewcommand{\arraystretch}{1.2}
\begin{tabular}{@{}lcccc@{}}
\toprule
Case & $L_0=1$~nm & $L_0=1~\mu$m & $L_0=1$~mm & $30$~K$^\dagger$\\
\midrule
T & $(1,3)$ & $(3,7)$ & $(1,1)$ & $(5,7)$\\
C & $(3,3)$ & $(2,6)$ & $(1,1)$ & $(5,7)$\\
P & $(4,4)$ & $(6,9)$ & $(4,7)$ & $(6,11)$\\
H & $(1,3)$ & $(3,5)$ & $(1,1)$ & $(5,7)$\\
\bottomrule
\end{tabular}
\end{table}

\subsection{Accuracy of the PGD solution}\label{sec:accuracy}
\begin{figure}[!tbp]
\centering
\includegraphics[width=\textwidth,height=0.81\textheight,keepaspectratio]{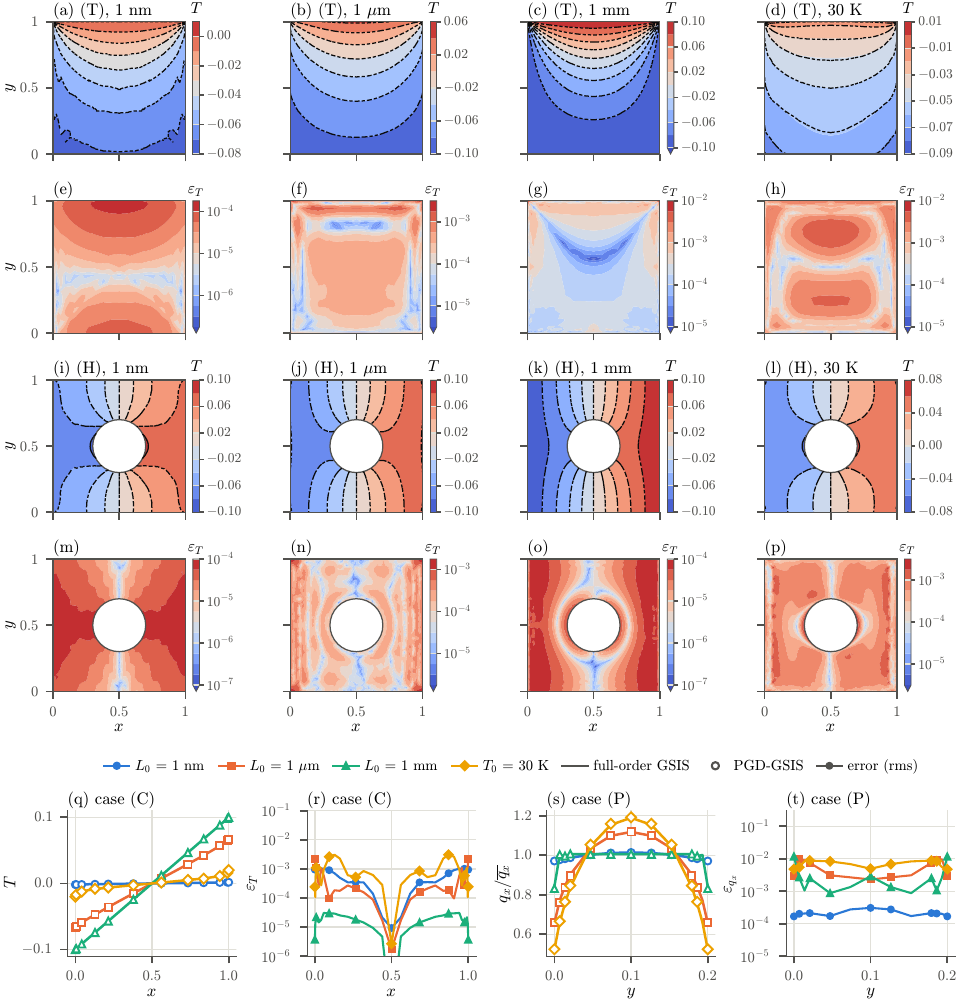}
\caption{PGD--GSIS (Algorithm~\ref{alg:PGD_algorithm}) and full-order GSIS fields. In (a)--(p), columns correspond to $L_0=1$~nm, $1~\mu$m and $1$~mm at $300$~K, followed by the $30$~K runs. (a)--(d), (i)--(l): temperature in (T), (H), with PGD colours and full-order dashed isotherms; (e)--(h), (m)--(p): local error $\varepsilon_T$. (q, r): slab (C) temperature and RMS $\varepsilon_T$, averaged over $y$. (s, t): channel (P) flux $q_x/\overline{q_x}$ and RMS $\varepsilon_{q_x}$, averaged over $x$. Profiles use full-order lines and PGD open markers; errors follow Section~\ref{sec:accuracy}.}
\label{fig:profiles}
\end{figure}

The reduced solver reproduces the full-order fields with a small number of modes (Table~\ref{tab:results} and Fig.~\ref{fig:profiles}). In the ballistic and diffusive regimes, automatic enrichment usually stops after 3--11 greedy modes, with temperature errors no greater than $0.033\%$. The symmetric ballistic slab (C) reaches the 20-mode cap; its sensitivity is discussed in Section~\ref{sec:jointupdate}. Transitional runs use 11--20 modes, with temperature errors of $0.015\%$--$0.036\%$ and a channel heat-flux error of $0.48\%$.

At $30$~K, all four runs reach 20 greedy modes. Temperature errors in (T), (C) and (H) are $0.068\%$--$0.20\%$, and the streamwise heat-flux error in (P) is $0.72\%$. Extending to 60 modes lowers them to $0.012\%$--$0.028\%$ and $0.035\%$, respectively. Section~\ref{sec:fourierTest} relates this slower convergence to the construction of the greedy pairs.

Figure~\ref{fig:profiles} resolves the local differences using $\varepsilon_T=|T_\mathrm{PGD}-T_\mathrm{full}|/\Delta T$ and $\varepsilon_{q_x}=|q_{x,\mathrm{PGD}}-q_{x,\mathrm{full}}|/\overline{q_x}$, where $\overline{q_x}$ is the mean full-order channel flux. Local temperature errors stay below $1\%$; the largest heat-flux differences occur near walls, corners and the hole. Heat flux is more demanding in the diffusive regime because it depends on small anisotropic contributions.

\begin{figure}[!tbp]
\centering
\includegraphics[width=\textwidth,height=0.82\textheight,keepaspectratio]{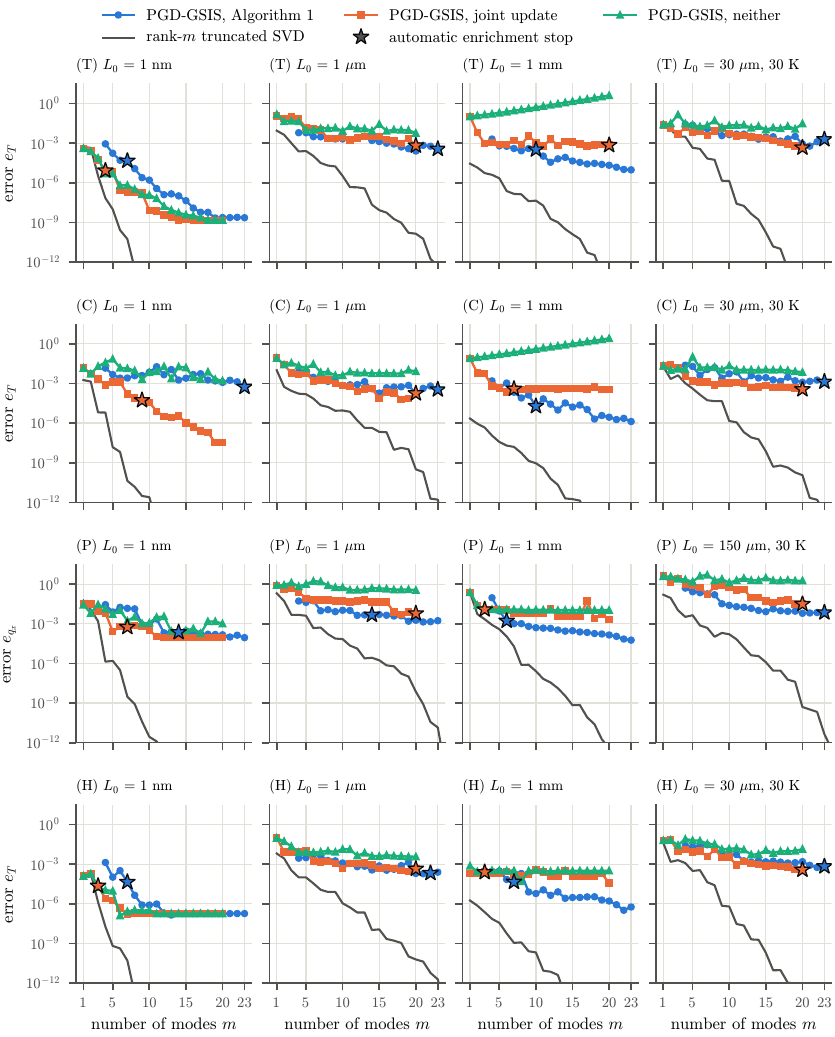}
\caption{Enrichment histories for PGD--GSIS with Algorithm~\ref{alg:PGD_algorithm} (circles), joint updates (squares), or neither correction (triangles), and rank-$m$ truncated SVD (gray). The variants are defined in Section~\ref{sec:jointupdate}. The total mode count $m$ includes three macroscopic modes for Algorithm~\ref{alg:PGD_algorithm}. Stars mark automatic enrichment endpoints under the same stopping criterion ($tol_\mathrm{en}=10^{-3}$) and a cap of 20 greedy modes; their colours match the corresponding curves. Curves continue beyond these endpoints. Rows: (T), (C), (P), (H); columns: $L_0=1$~nm, $1~\mu$m and $1$~mm at $300$~K, then the $30$~K runs. Error $e$ is defined in Section~\ref{sec:setup}.}
\label{fig:error_modes}
\end{figure}

The enrichment histories in Fig.~\ref{fig:error_modes} show that further modes continue to reduce the error after automatic stopping, especially in the diffusive regime. The gap to the truncated SVD measures the additional cost of constructing modes by alternating solves. Stars mark the automatic stopping points; the remaining curves use the fixed-mode settings of Section~\ref{sec:setup}.

\begin{table}[!tb]
\centering
\caption{Accuracy and cost of Algorithm~\ref{alg:PGD_algorithm} and the joint update (Section~\ref{sec:jointupdate}), with $tol_\mathrm{en}=10^{-3}$ and $M_\mathrm{max}=20$; full-order GSIS uses $tol=10^{-5}$. Errors are defined in Section~\ref{sec:setup}. $N_\mathrm{it}$: synthetic iterations; $M$: greedy modes; time: seconds. $N_{\omega p}=24$; $^\dagger$: $30$~K runs with $N_{\omega p}=48$; $^*$: stopping criterion not met at $M_\mathrm{max}$.}
\label{tab:results}
\linespread{1}\small
\renewcommand{\arraystretch}{1.2}
\setlength{\tabcolsep}{2.8pt}
\begin{tabular}{llcccccccccc}
\toprule
  & & \multicolumn{2}{c}{full order} & \multicolumn{4}{c}{Algorithm~\ref{alg:PGD_algorithm}} & \multicolumn{4}{c}{joint update}\\
\cmidrule(lr){3-4}\cmidrule(lr){5-8}\cmidrule(lr){9-12}
Case & $L_0$ & $N_\mathrm{it}$ & time & $M$ & $e_T$ & $e_{\bm q}$ & time & $M$ & $e_T$ & $e_{\bm q}$ & time\\
\midrule
T & 1 nm & 7 & 0.72 & 4 & $4.6\times10^{-5}$ & $1.3\times10^{-4}$ & 0.53 & 4 & $8.3\times10^{-6}$ & $4.6\times10^{-5}$ & 0.47\\
 & 1 $\mu$m & 47 & 3.15 & 20$^*$ & $3.6\times10^{-4}$ & $1.4\times10^{-3}$ & 2.67 & 20$^*$ & $6.4\times10^{-4}$ & $5.4\times10^{-3}$ & 3.20\\
 & 1 mm & 18 & 1.34 & 7 & $3.3\times10^{-4}$ & $4.4\times10^{-3}$ & 0.97 & 20$^*$ & $7.0\times10^{-4}$ & $6.1\times10^{-2}$ & 3.24\\
 & 30 $\mu$m$^\dagger$ & 73 & 10.24 & 20$^*$ & $2.0\times10^{-3}$ & $2.9\times10^{-3}$ & 2.68 & 20$^*$ & $4.6\times10^{-4}$ & $4.4\times10^{-3}$ & 3.48\\
C & 1 nm & 168 & 4.15 & 20$^*$ & $5.5\times10^{-4}$ & $1.7\times10^{-4}$ & 1.57 & 9 & $5.4\times10^{-5}$ & $3.8\times10^{-5}$ & 0.78\\
 & 1 $\mu$m & 67 & 1.72 & 20$^*$ & $3.5\times10^{-4}$ & $1.5\times10^{-3}$ & 1.54 & 20$^*$ & $1.8\times10^{-4}$ & $4.6\times10^{-4}$ & 1.59\\
 & 1 mm & 24 & 0.65 & 7 & $1.9\times10^{-5}$ & $1.0\times10^{-3}$ & 0.43 & 7 & $3.9\times10^{-4}$ & $1.5\times10^{-3}$ & 0.48\\
 & 30 $\mu$m$^\dagger$ & 105 & 5.67 & 20$^*$ & $1.4\times10^{-3}$ & $2.0\times10^{-3}$ & 1.64 & 20$^*$ & $3.6\times10^{-4}$ & $2.9\times10^{-4}$ & 1.74\\
P & 1 nm & 96 & 2.80 & 11 & $1.2\times10^{-5}$ & $2.3\times10^{-4}$ & 1.00 & 7 & $2.7\times10^{-4}$ & $5.7\times10^{-4}$ & 0.70\\
 & 1 $\mu$m & 83 & 2.43 & 11 & $1.5\times10^{-4}$ & $4.8\times10^{-3}$ & 1.01 & 20$^*$ & $5.1\times10^{-4}$ & $6.1\times10^{-3}$ & 1.92\\
 & 1 mm & 24 & 0.77 & 3 & $1.2\times10^{-5}$ & $1.7\times10^{-3}$ & 0.27 & 3 & $1.4\times10^{-5}$ & $1.2\times10^{-2}$ & 0.24\\
 & 150 $\mu$m$^\dagger$ & 118 & 7.10 & 20$^*$ & $9.6\times10^{-4}$ & $7.3\times10^{-3}$ & 1.86 & 20$^*$ & $4.5\times10^{-3}$ & $3.1\times10^{-2}$ & 2.01\\
H & 1 nm & 13 & 3.00 & 4 & $4.5\times10^{-5}$ & $8.4\times10^{-5}$ & 2.22 & 3 & $2.3\times10^{-5}$ & $1.6\times10^{-4}$ & 1.45\\
 & 1 $\mu$m & 47 & 8.98 & 19 & $2.1\times10^{-4}$ & $1.7\times10^{-3}$ & 9.50 & 20$^*$ & $4.5\times10^{-4}$ & $4.3\times10^{-3}$ & 11.49\\
 & 1 mm & 26 & 4.88 & 4 & $4.6\times10^{-5}$ & $1.3\times10^{-3}$ & 2.02 & 3 & $2.5\times10^{-4}$ & $9.2\times10^{-3}$ & 1.73\\
 & 30 $\mu$m$^\dagger$ & 93 & 35.74 & 20$^*$ & $6.8\times10^{-4}$ & $7.1\times10^{-3}$ & 11.19 & 20$^*$ & $3.8\times10^{-4}$ & $3.6\times10^{-3}$ & 13.17\\
\bottomrule
\end{tabular}
\end{table}

\subsection{Comparison of macroscopic modes and joint updates}\label{sec:jointupdate}
Figure~\ref{fig:error_modes} compares three PGD--GSIS variants: Algorithm~\ref{alg:PGD_algorithm} with macroscopic modes, joint spectral updates~\eqref{eq:updateW_r}, and neither correction. The latter two omit macroscopic modes, and ``neither'' also keeps retained spectral factors frozen. Both alternatives refresh the source through GSIS every alternating step; Algorithm~\ref{alg:PGD_algorithm} uses every second step. We compare 20 greedy modes: $m=20$ for the alternatives and $m=23$ with the three macroscopic pairs.

Without either correction, stale spectral factors cause large transitional errors and growing diffusive errors. In cases (T) and (C), the latter reach $410\%$ and $260\%$. Reoptimizing the spectral factors on the same spatial bases can give distribution errors below $0.3\%$, identifying source inconsistency as the cause of failure.

Joint updates remove this instability and give highly accurate ballistic solutions. Macroscopic modes are more effective in the diffusive regime, where their errors after 20 greedy modes are 37--260 times smaller, and in most transitional cases. The finite-$30$~K comparison is mixed: joint updates are more accurate for (T), (C) and (H), while macroscopic modes give the smaller channel error ($0.72\%$ versus $3.1\%$). The hydrodynamic-limit test in Section~\ref{sec:APtest} separates the two treatments more clearly.

Symmetric ballistic cases are sensitive to cancellation when the constant initial mode is nearly orthogonal to the residual. In slab (C), the temperature error is $0.055\%$ of $\Delta T$, or $13\%$ of the small internal temperature field. Changing the arithmetic order reduces the error relative to $\Delta T$ to $0.0061\%$.

Tests with $N_\mathrm g=1$, 2, 5 and one update per enrichment support the choice $N_\mathrm g=2$: more frequent updates cost 17\% more without a consistent accuracy gain, while less frequent updates increase the error. Resetting the macroscopic modes at every source update is essential; delayed resets can make the hydrodynamic channel fail.

\begin{figure}[!tb]
\centering
\includegraphics[width=\textwidth]{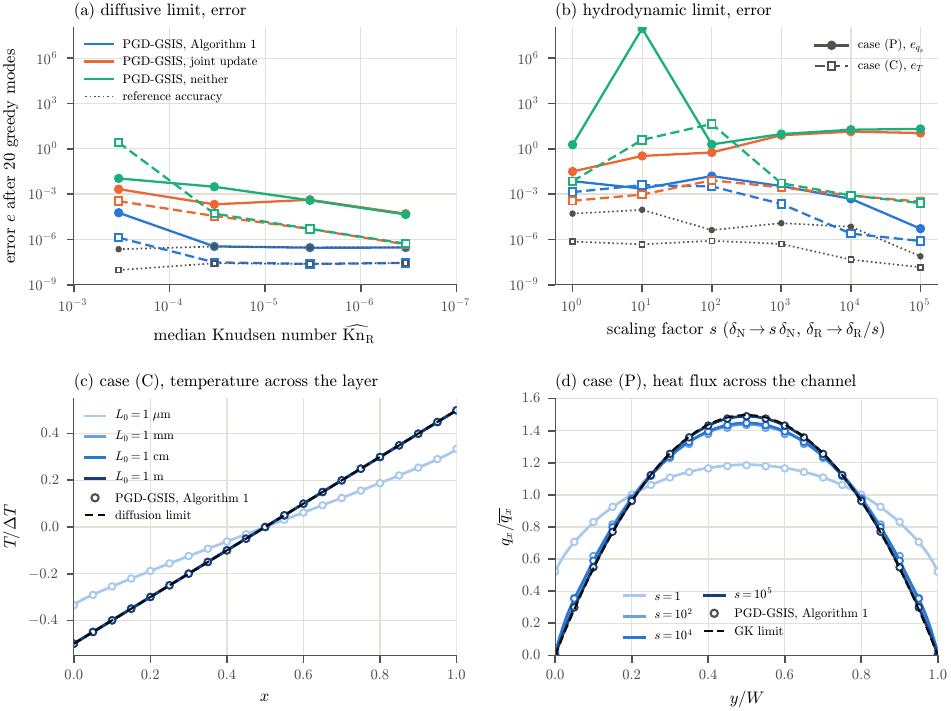}
\caption{Fixed-mesh limit tests: diffusion at $300$~K (left) and hydrodynamics at $30$~K (right), with $(\delta_\NN,\delta_\RR)\mapsto(s\delta_\NN,\delta_\RR/s)$. The diffusive axis uses $\widehat{\mathrm{Kn}}_\RR=\hat\lambda_\RR/L_0$, where $\hat\lambda_\RR=0.34~\mu$m is the heat-capacity-weighted median resistive mean free path. All PGD--GSIS results use 20 greedy modes. (a, b) Errors for Algorithm~\ref{alg:PGD_algorithm}, joint updates and neither correction: circles, channel (P), $e_{q_x}$; squares, slab (C), $e_T$; dotted, reference error against converged full-order solutions. (c) Slab temperature at $y=0.1$; dashed: $T_\mathrm F=-0.1+0.2x$. (d) Channel flux $q_x/\overline{q_x}$, averaged over $0.3\le x\le0.7$; dashed: Guyer--Krumhansl Poiseuille profile. Profiles compare full-order lines with Algorithm~\ref{alg:PGD_algorithm} open markers.}
\label{fig:ap}
\end{figure}

\subsection{Diffusive and hydrodynamic limits}\label{sec:APtest}
\paragraph{Diffusive limit} Cases (C) and (P) are extended to $L_0=1$~cm--$1$~m on the same spatial, angular and spectral grid, reducing $\widehat{\mathrm{Kn}}_\RR=\hat\lambda_\RR/L_0$ from $3.4\times10^{-5}$ to $3.4\times10^{-7}$. Figure~\ref{fig:ap}(a,c) compares the errors and the approach to the linear temperature profile $T_\mathrm F=-0.1+0.2x$.

The full-order solution approaches Fourier conduction, and PGD reproduces that limit on the fixed mesh. Automatic enrichment uses only 3--4 greedy modes for $L_0\ge1$~cm, with no growth as the mean free path decreases. With 20 modes, the differences from the reference reach its numerical accuracy, consistent with the leading rank-three correction in Eq.~\eqref{eq:AP_G}.

The joint update also remains accurate in this diffusive test, although its errors are larger than those of the macroscopic-mode formulation. The distinction becomes decisive in the hydrodynamic limit.

\paragraph{Hydrodynamic limit} We multiply $\delta_\NN$ by $s$ and divide $\delta_\RR$ by $s$, with $s=10,\ldots,10^5$, on the fixed mesh. The normal Knudsen number decreases to $2.1\times10^{-6}$ and $\ell_\mathrm{GK}$ approaches $0.34L_0=1.7W$. The limiting channel profile is $q_x\propto1-\cosh((y-W/2)/\ell_\mathrm{GK})/\cosh(W/(2\ell_\mathrm{GK}))$.

The full-order mean flux approaches the Guyer--Krumhansl value from 14.8 times that value at $s=1$ to 1.015 at $s=10^5$. The slow approach reflects low-frequency LA and TA phonons that remain weakly scattered. PGD follows the reference profiles (Fig.~\ref{fig:ap}b,d). At $s=10^5$, automatic enrichment uses 8 modes in (P) and 13 in (C), with errors of $0.018\%$ in streamwise heat flux and $0.00015\%$ in temperature, respectively.

PGD--GSIS with neither correction diverges for channel (P) at $s=10$. Joint updates also lose the hydrodynamic limit: their channel heat-flux errors reach $57\%$--$1400\%$ for $s\ge10^2$. The macroscopic-mode formulation retains the drifting equilibrium and remains accurate as normal scattering strengthens.

\subsection{Convergence rate and Fourier analysis}\label{sec:fourierTest}
\begin{figure}[!tb]
\centering
\includegraphics[width=\textwidth]{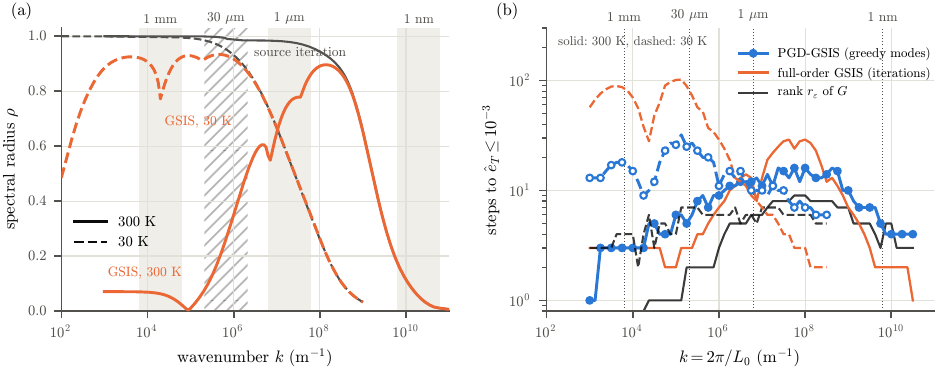}
\caption{Fourier convergence for a periodic mode (Section~\ref{sec:fourier}). (a) Spectral radii of source iteration (gray) and GSIS (orange): $300$~K solid, $30$~K dashed. Shading marks $2\pi/L\le k\le20\pi/L$; hatching marks $L=30~\mu$m. (b) Steps after which $\hat e_T$ stays below $0.1\%$: idealized PGD--GSIS greedy modes (five synthetic updates per mode) and full-order GSIS iterations, alongside the $\varepsilon$-rank of $G$. Here $k=2\pi/L_0$; vertical lines mark benchmark lengths.}
\label{fig:fourier}
\end{figure}

Fourier analysis explains how synthetic updates reduce the source-iteration cost (Fig.~\ref{fig:fourier}a). At $300$~K, the long-wave source-iteration radius approaches one, while the GSIS radius tends to 0.071. GSIS is less effective over the transitional and $30$~K hydrodynamic wavelength bands, where its radius reaches about 0.9.

The idealized enrichment in Fig.~\ref{fig:fourier}(b) reaches $0.1\%$ temperature-amplitude error with at most 16 modes at $300$~K and 32 at $30$~K, compared with up to 32 and 117 full-order GSIS iterations. Repeated source updates therefore reduce the mode count substantially. The count remains above the non-equilibrium rank because each pair must also represent the response to the changing source.

The $300$~K computations follow these trends. At $30$~K, the main bottleneck is the finite alternating construction: after 20 greedy modes, hydrodynamic errors are 45--1400 times those of the rank-10 SVD. Additional source updates alone do not close this gap. More accurate greedy pairs are needed to approach the convergence attainable in the idealized analysis.

\subsection{Computational cost}\label{sec:cost}
\begin{figure}[!b]
\centering
\includegraphics[width=\textwidth]{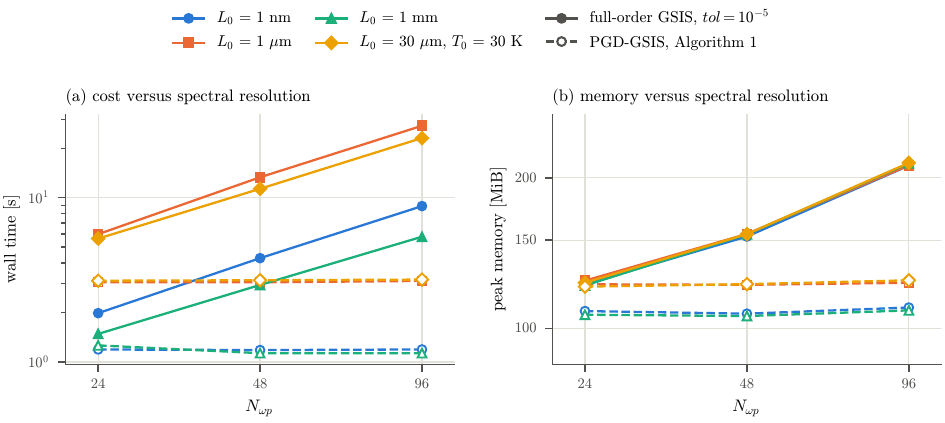}
\caption{Spectral scaling of (a) wall time and (b) peak memory for cavity (T), with regularized ZA dispersion. Full-order GSIS: solid, filled markers, $tol=10^{-5}$; Algorithm~\ref{alg:PGD_algorithm}: dashed, open markers, $tol_\mathrm{en}=10^{-3}$, $M_\mathrm{max}=20$. Benchmark conditions and timing procedure follow Section~\ref{sec:cost}.}
\label{fig:cost}
\end{figure}

Both solvers use an Apple M3 processor and 4 OpenMP threads, parallelizing transport sweeps over direction. We report the fastest of three runs, including setup and output; peak memory is the maximum resident set size. Table~\ref{tab:results} gives baseline timings, and Fig.~\ref{fig:cost} shows spectral scaling.

With 24 spectral points, PGD is 1.1--2.9 times faster in eleven of twelve cases; case (H) at $1~\mu$m is 6\% slower. The gain is modest because up to 23 separated pairs are comparable in size to the 24-point full-order state. Automatic stopping saves work where few modes suffice. With 48 spectral points in the hydrodynamic runs, PGD is 3.2--3.8 times faster.

The advantage grows under spectral refinement. For the cavity tests, full-order wall time increases approximately linearly from 24 to 96 points, while PGD remains at 1.1--3.2~s. At 96 points it is 5--9 times faster, with temperature errors below $0.3\%$ of the imposed difference. Full-order peak memory is 212--214~MiB, compared with 109--125~MiB for PGD, a reduction of approximately 42--49\%.

Efficiency depends on the number of greedy modes. Increasing the hydrodynamic runs to 60 modes improves accuracy but costs 1.07--1.28 times as much as full-order GSIS, consistent with the rank-dependent work in Section~\ref{sec:complexity}.

\section{Conclusions and outlook}\label{sec:conclusion}

We have addressed source consistency in nongray PGD--GSIS, where frequency-dependent scattering couples transport regimes through low-order moments. Three macroscopic modes track the source and recover the local equilibrium, including drift, as collisions strengthen. A four-field synthetic system updates both pseudo-temperatures and drift, while greedy modes resolve the remaining transport correction. The reset-dependent error analysis and fixed-mesh tests support recovery of the diffusive and hydrodynamic limits, including the hydrodynamic regime in which the tested joint spectral update loses accuracy.

Synthetic updates during enrichment reduce the source-iteration cost without reconstructing the full distribution. In four graphene configurations, up to 20 greedy modes give temperature errors below $0.3\%$ of the imposed difference. For cavity benchmarks with 96 spectral points, the reported stopping criteria give a 5--9-fold speedup over full-order GSIS and approximately 42--49\% lower peak memory. The gains increase with spectral resolution, where full-order costs grow while the required rank changes little.

The hydrodynamic calculations identify greedy-pair construction as the next efficiency bottleneck. Future work will focus on improved initialization and residual-based enrichment, followed by extensions to three-dimensional geometries, anisotropic dispersion and broader scattering models.

\appendix
\section{Discontinuous Galerkin discretization of the space--angle problem}\label{app:DG}
The computational domain $\mathcal D\subset\mathbb R^2$ is partitioned into $N_\mathrm{el}$ triangles $\mathcal D_i$. On each element the space--angle modes are approximated in the space $\mathcal P^k(\mathcal D_i)$ of polynomials of degree $k$ with the nodal basis $\{\varphi_l\}_{l=1}^{K}$, $K=(k+1)(k+2)/2$, and the direction is discretized by $N_\Omega$ ordinates $\theta_j$ with weights $\Delta\theta_j$:
\begin{equation}
X_m\left(\bm{x},\theta_j\right)\big|_{\mathcal D_i}=\sum_{l=1}^K\varphi_l\left(\bm{x}\right)\mathbb{X}_m^{l,i,j}.
\end{equation}
The spatial modes~\eqref{eq:spatialModes} are evaluated with the same quadrature,
\[
\mathbb Y_m^{l,i}=\sum_j\Delta\theta_j\mathbb X_m^{l,i,j},\qquad
\mathbb Z_{m}^{l,i}=\sum_j\Delta\theta_j\bm\Omega_j\mathbb X_m^{l,i,j}.
\]
With $(a,b)_{\mathcal D_i}=\int_{\mathcal D_i}ab\,\dd\bm x$, $\langle a,b\rangle_{\partial\mathcal D_i}=\int_{\partial\mathcal D_i}ab\,\dd s$ and $(\bm\Omega\cdot\bm n)^\pm=\frac12(\bm\Omega\cdot\bm n\pm|\bm\Omega\cdot\bm n|)$, the weak form of Eq.~\eqref{eq:spaceMode} for direction $\bm\Omega_j$ in element $\mathcal D_i$ reads: for $s=1,\ldots,K$,
\begin{equation}
\begin{split}
&\hat\alpha_{mm}\left(\varphi_s,X_m\right)_{\mathcal D_i}-\hat\beta_{mm}\left(\bm\Omega_j\cdot\nabla\varphi_s,X_m\right)_{\mathcal D_i}+\hat\beta_{mm}\left\langle\varphi_s,(\bm\Omega_j\cdot\bm n)^+X_m\right\rangle_{\partial\mathcal D_i}+\left\langle\varphi_s,(\bm\Omega_j\cdot\bm n)^-G_m\right\rangle_{\partial\mathcal D_i}\\
&=\left(\varphi_s,\hat s_\RR T_\RR+\hat s_\NN T_\NN+\hat s_u\bm\Omega_j\cdot\bm u\right)_{\mathcal D_i}
-\sum_{r=1}^{m-1}\left[\hat\alpha_{mr}\left(\varphi_s,X_r\right)_{\mathcal D_i}+\hat\beta_{mr}\,\mathcal T_{i,j}(\varphi_s,X_r)\right],
\end{split}
\label{eq:DG_spaceMode}
\end{equation}
where the upwind transport form of a previously computed mode is
\begin{equation}
\mathcal T_{i,j}(\varphi_s,X_r)=-\left(\bm\Omega_j\cdot\nabla\varphi_s,X_r\right)_{\mathcal D_i}+\left\langle\varphi_s,(\bm\Omega_j\cdot\bm n)^+X_r+(\bm\Omega_j\cdot\bm n)^-X_r^\mathrm{ext}\right\rangle_{\partial\mathcal D_i\setminus\Gamma_w},
\end{equation}
and $\Gamma_w$ denotes the faces on thermalizing and diffuse walls, on which the inflow of the previous modes is not counted. The exterior trace $X^\mathrm{ext}$ is the trace of the neighboring element on interior faces, the trace of the paired element on periodic faces, and the trace of the same element in the reflected direction $\bm\Omega_{j'}$ on specular walls. The inflow term $G_m$ of the current mode is
\begin{equation}
G_m=\begin{cases}
\hat\beta_{mm}X_m^\mathrm{ext}, & \text{interior faces and specular walls},\\
\hat\beta_{mm}X_m^\mathrm{ext}+\spec{vC_{\omega,p}W_m}\Delta T/(2\pi), & \text{periodic faces},\\
\spec{vC_{\omega,p}W_m}T_w/(2\pi), & \text{thermalizing walls},\\
\spec{vW_mI_w}, & \text{diffuse adiabatic walls},
\end{cases}
\end{equation}
i.e.\ on walls the prescribed incoming intensity of the whole distribution is projected onto $W_m$, as in Eq.~\eqref{eq:boundaryLoad}. On a diffuse adiabatic face $f$, Eq.~\eqref{eq:diffuseBC} for the separated distribution gives, for each spectral point,
\begin{equation}
I_w(\omega,p)=\frac{\sum_{r=1}^mW_r(\omega,p)\,\Phi_r^f}{\int_{\bm\Omega\cdot\bm n<0}|\bm\Omega\cdot\bm n|\,\dd\theta},\qquad
\Phi_r^f=\int_{\bm\Omega\cdot\bm n>0}(\bm\Omega\cdot\bm n)X_r\,\dd\theta,
\end{equation}
where $\Phi_r^f$ is represented in the face basis. The outgoing moments $\Phi_r^f$ are computed once per mode, so the cost of the wall data grows linearly with $m$.

In matrix form, Eq.~\eqref{eq:DG_spaceMode} for element $i$ and direction $j$ reads
\begin{equation}
\left[\hat\alpha_{mm}\mathsf M_i+\hat\beta_{mm}\left(-\Omega_{j,x}\mathsf S^x_i-\Omega_{j,y}\mathsf S^y_i+\sum_{f=1}^3(\bm\Omega_j\cdot\bm n_f)^+\mathsf E_{i,f}\right)\right]\mathbb X_m^{i,j}=\mathbb F_m^{i,j},
\end{equation}
Here $(\mathsf M_i)_{sl}=(\varphi_s,\varphi_l)_{\mathcal D_i}$, $(\mathsf S^x_i)_{sl}=(\partial_x\varphi_s,\varphi_l)_{\mathcal D_i}$, $(\mathsf S^y_i)_{sl}=(\partial_y\varphi_s,\varphi_l)_{\mathcal D_i}$ and $(\mathsf E_{i,f})_{sl}=\langle\varphi_s,\varphi_l\rangle_f$. The load $\mathbb F_m^{i,j}$ contains the source, retained modes and inflow $G_m$. Each $K\times K$ matrix is assembled and factorized immediately before its upwind solve; factors are discarded afterwards. Directions are parallelized except when coupled by specular reflection.

The coefficients of the frequency problem are computed from the same discrete forms,
\[
\begin{aligned}
\alpha_{\ell r}&=\sum_{i,j}\Delta\theta_j(\mathbb X_\ell^{i,j})^\mathsf{T}\mathsf M_i\mathbb X_r^{i,j},\\
\beta_{\ell r}&=\sum_{i,j}\Delta\theta_j\sum_s\mathbb X_\ell^{s,i,j}\mathcal T_{i,j}(\varphi_s,X_r).
\end{aligned}
\]
Only greedy space--angle fields are stored. Macroscopic modes follow from the current fields, and projections are assembled element by element using the mass and transport operators or their adjoints.

\section{Hybridizable discontinuous Galerkin discretization of the synthetic equations}\label{app:HDG}
Let $\bm{\mathcal W}=(\delta T_\RR,\delta T_\NN,\delta u_x,\delta u_y)^\mathsf T$. Introducing the gradients $\bm{\mathcal Q}_x=\partial_x\bm{\mathcal W}$ and $\bm{\mathcal Q}_y=\partial_y\bm{\mathcal W}$, Eq.~\eqref{eq:GSIS_increment} is written as the first-order system
\begin{equation}
\mathsf C\bm{\mathcal W}+\partial_x\bm F_x+\partial_y\bm F_y=\bm{\mathcal R},\qquad
\bm F_x=\mathsf A_x\bm{\mathcal W}-\mathsf D_{xx}\bm{\mathcal Q}_x-\mathsf D_{xy}\bm{\mathcal Q}_y,\qquad
\bm F_y=\mathsf A_y\bm{\mathcal W}-\mathsf D_{yx}\bm{\mathcal Q}_x-\mathsf D_{yy}\bm{\mathcal Q}_y,
\label{eq:HDG_system}
\end{equation}
where $\bm{\mathcal R}$ is the right-hand side of Eq.~\eqref{eq:GSIS_increment} and the nonzero entries of the coefficient matrices are
\begin{equation}
\begin{gathered}
\mathsf C_{21}=-\mathsf C_{22}=\sigma_T,\quad \mathsf C_{33}=\mathsf C_{44}=\sigma_u,\\
(\mathsf A_x)_{13}=(\mathsf A_y)_{14}=A,\quad (\mathsf A_x)_{23}=(\mathsf A_y)_{24}=A_\RR,\quad
(\mathsf A_x)_{31}=(\mathsf A_y)_{41}=P_\RR,\quad (\mathsf A_x)_{32}=(\mathsf A_y)_{42}=P_\NN,\\
(\mathsf D_{xx})_{1:2,1:2}=(\mathsf D_{yy})_{1:2,1:2}=\mathsf D_T=\begin{pmatrix}\kappa_\RR&\kappa_\NN\\ \kappa_{\RR\RR}&\kappa_{\RR\NN}\end{pmatrix},\\
(\mathsf D_{xx})_{33}=(\mathsf D_{yy})_{44}=3\mu,\quad (\mathsf D_{xx})_{44}=(\mathsf D_{yy})_{33}=\mu,\quad
(\mathsf D_{xy})_{34}=(\mathsf D_{xy})_{43}=(\mathsf D_{yx})_{34}=(\mathsf D_{yx})_{43}=\mu .
\end{gathered}
\end{equation}
In each element the twelve fields $(\bm{\mathcal W},\bm{\mathcal Q}_x,\bm{\mathcal Q}_y)$ are approximated in $\mathcal P^k(\mathcal D_i)$, and on each face the trace $\hat{\bm{\mathcal W}}$ of the four primary fields is approximated in $\mathcal P^k(f)$. The local problem is: for all test functions $\varphi\in\mathcal P^k(\mathcal D_i)$,
\begin{equation}
\begin{aligned}
(\varphi,\bm{\mathcal Q}_x)_{\mathcal D_i}+(\partial_x\varphi,\bm{\mathcal W})_{\mathcal D_i}-\langle\varphi,\hat{\bm{\mathcal W}}n_x\rangle_{\partial\mathcal D_i}&=\bm 0,\\
(\varphi,\bm{\mathcal Q}_y)_{\mathcal D_i}+(\partial_y\varphi,\bm{\mathcal W})_{\mathcal D_i}-\langle\varphi,\hat{\bm{\mathcal W}}n_y\rangle_{\partial\mathcal D_i}&=\bm 0,\\
(\varphi,\mathsf C\bm{\mathcal W})_{\mathcal D_i}-(\partial_x\varphi,\bm F_x)_{\mathcal D_i}-(\partial_y\varphi,\bm F_y)_{\mathcal D_i}+\langle\varphi,\hat{\bm F}_n\rangle_{\partial\mathcal D_i}&=(\varphi,\bm{\mathcal R})_{\mathcal D_i},
\end{aligned}
\label{eq:HDG_local}
\end{equation}
with the numerical flux
\begin{equation}
\hat{\bm F}_n=n_x\bm F_x(\bm{\mathcal W},\bm{\mathcal Q}_x,\bm{\mathcal Q}_y)+n_y\bm F_y(\bm{\mathcal W},\bm{\mathcal Q}_x,\bm{\mathcal Q}_y)+\mathsf S\left(\bm{\mathcal W}-\hat{\bm{\mathcal W}}\right).
\label{eq:HDG_flux}
\end{equation}
The divergence terms of $\bm{\mathcal R}$ are evaluated in weak form with the kinetic volume and face moments of $I_m$, the face moments being computed from the upwind kinetic traces. The stabilization matrix $\mathsf S$ is block diagonal. Its temperature block, $\mathsf S_T=\mathsf D_T/h+C_\mathrm vc_h\mathsf P^{-1}$ with $\mathsf P^{-1}=\begin{pmatrix}1&1\\1&0\end{pmatrix}$, combines the diffusion scale with a characteristic speed $c_h=\spec{C_{\omega,p}v\xi}/\sqrt{2C_\mathrm v\spec{C_{\omega,p}\xi^2}}$; its momentum block is $s_u\mathsf I_2$ with $s_u=\max\left(\mu/h,\ \mu_2/h,\ \sigma_uh,\ \frac12\spec{C_{\omega,p}\xi^2}c_h,\ \beta_\RR h\right)$, where $\mu_2=\frac14\spec{C_{\omega,p}v\xi}\spec{C_{\omega,p}nv\xi/\delta_\CC}/C_\mathrm v$, $\beta_\RR=\frac12\spec{C_{\omega,p}\delta_\RR\xi^2}$ and $h$ is the element diameter.

The traces are determined by the conservation of the numerical flux: $\hat{\bm F}_n^{+}+\hat{\bm F}_n^{-}=\bm 0$ on interior faces and between paired periodic faces, where a temperature jump $\Delta T$ adds the jump $(P_\RR+P_\NN)\Delta T\,\bm n=A\,\Delta T\,\bm n$ of the equilibrium momentum flux (the energy flux and $\bm J_\RR$ are continuous). On thermalizing, diffuse and specular walls the numerical flux is replaced by the half-range kinetic wall flux of the four balance laws, linearized about the current state with its Jacobian with respect to $\bm{\mathcal W}$, which is evaluated with the combined equilibrium $I_\CC^\eq$ and is independent of the PGD modes. If no thermalizing wall is present, the temperature is determined only up to a constant, which is fixed by a zero mean temperature of both the kinetic moments and the synthetic solution, enforced by a scalar Lagrange multiplier in the global system.

The mode-independent coefficients allow local elimination and factorization of the sparse trace system once at initialization. Each update then requires a trace backsolve and element-wise recovery of $(\bm{\mathcal W},\bm{\mathcal Q}_x,\bm{\mathcal Q}_y)$.

\section{Spectral separation and low-rank structure}\label{app:lowrank}
The characteristic representation explains the ballistic and diffusive ranks and the transitional singular-value decay used in Section~\ref{sec:lowrank}.
\subsection{Characteristic representation}\label{app:characteristics}
Dividing Eq.~\eqref{eq:BTE_nondim} by $v$ and writing $I=C_{\omega,p}\,g$ gives
\begin{equation}
\bm\Omega\cdot\nabla g+a_\CC\,g=\frac{1}{2\pi}\left[a_\RR T_\RR+a_\NN\left(T_\NN+\xi\bm\Omega\cdot\bm u\right)\right],\qquad a_{\RR,\NN}=\frac{\delta_{\RR,\NN}}{v}=\frac{1}{\mathrm{Kn}_{\RR,\NN}}.
\label{eq:lr_gray}
\end{equation}
On a thermalizing wall $g=T_w/(2\pi)$; on a diffuse adiabatic wall the re-emitted distribution is $C_{\omega,p}T_w/(2\pi)$ with a wall temperature fixed by the energy balance, so that $g$ is again the same for all spectral points; and across the periodic boundaries of case (P), $g$ jumps by $\Delta T/(2\pi)$. The boundary data $g_b$ therefore do not depend on $(\omega,p)$. With $s_b(\bm x,\bm\Omega)$ the distance from $\bm x$ to the boundary in the direction $-\bm\Omega$ (for periodic boundaries the characteristics are continued through the periodic images), integration of Eq.~\eqref{eq:lr_gray} along the characteristics gives Eq.~\eqref{eq:lr_char} with
\begin{equation}
E_b(a)=e^{-as_b}g_b,\qquad
E_\RR(a)=\frac{1}{2\pi}\int_0^{s_b}e^{-as}\,T_\RR(\bm x-s\bm\Omega)\,\dd s,
\end{equation}
and $E_\NN$ and $E_u$ defined in the same way with $T_\NN$ and $\bm\Omega\cdot\bm u$. The spectral point enters only through the scalars $a_\RR$, $a_\NN$ and $\xi$ and through the attenuation $e^{-a_\CC s}$. If $e^{-as}$ is approximated by $\sum_{k=1}^r\alpha_k(a)\phi_k(s)$ for the values of $a_\CC$ present, Eq.~\eqref{eq:lr_char} gives an approximation of $I$ of rank at most $4r$, whose space--angle modes do not depend on the spectral discretization.

\subsection{Ballistic rank-one limit}\label{app:ballistic_rank}
For $a_\CC\to0$, $g\to E_b(0)=T_b(\bm x,\bm\Omega)/(2\pi)$, where $T_b$ is the temperature of the boundary point seen in the direction $-\bm\Omega$ (the wall temperature for a diffuse wall), so that $I\to C_{\omega,p}T_b/(2\pi)$ has rank one in any geometry. For case (C) the free-streaming distribution, $T_b=\mp0.1$ for $\Omega_x\gtrless0$, gives $T_\RR=T_\NN=0$ and a drift $u_x=u_0=-0.8\spec{C_{\omega,p}\delta_\NN\xi}/(2\pi C_\xi)$. Solving Eq.~\eqref{eq:lr_gray} with these macroscopic variables gives
\begin{equation}
I=\frac{C_{\omega,p}}{2\pi}\left[T_b\,e^{-a_\CC s_b}+\frac{a_\NN\xi}{a_\CC}\,u_0\Omega_x\left(1-e^{-a_\CC s_b}\right)\right],
\label{eq:lr_ballistic}
\end{equation}
with $s_b=x/\Omega_x$ for $\Omega_x>0$ and $s_b=(1-x)/|\Omega_x|$ for $\Omega_x<0$. For $L_0=1$~nm its normalized singular values, $1$, $7.66\times10^{-2}$, $2.16\times10^{-2}$, $1.40\times10^{-3}$ and $1.84\times10^{-4}$, agree with those of the full-order solution, $1$, $7.66\times10^{-2}$, $1.75\times10^{-2}$, $6.05\times10^{-4}$ and $1.80\times10^{-4}$; the second mode is due mainly to the ZA phonons of the lowest frequency ($a_\CC=0.69$).

\subsection{Diffusive expansion and singular values}\label{app:diffusive_svd}
For $a_\CC\to\infty$, Eq.~\eqref{eq:combined} gives, to first order in the Knudsen number, $I=I_\CC^\eq-(v/\delta_\CC)\bm\Omega\cdot\nabla I_\CC^\eq$. By Eq.~\eqref{eq:bal_JR}, $T_\RR-T_\NN=O(\mathrm{Kn}^2)$, so that $T_\RR=T_\NN=T$ to this order, and the momentum balance~\eqref{eq:bal_H} with $\mathsf H_\NN=\frac12\spec{C_{\omega,p}n\xi v}\,T\,\mathsf I+O(\mathrm{Kn})$ gives $\bm u=-b\nabla T$ with $b=\spec{C_{\omega,p}n\xi v}/\spec{C_{\omega,p}r\delta_\NN\xi^2}$. Hence
\begin{equation}
I=\frac{C_{\omega,p}}{2\pi}\left(T-f_1\,\bm\Omega\cdot\nabla T\right)+O(\mathrm{Kn}^2),\qquad f_1=\frac{v}{\delta_\CC}+n\xi b,
\label{eq:lr_CE}
\end{equation}
The coefficient $\frac12\spec{C_{\omega,p}vf_1}$ is the Callaway conductivity. Define the spectral factor $F_1=C_{\omega,p}f_1$. At first order, angular orthogonality reduces the singular-value ratio of Eq.~\eqref{eq:lr_CE} to that of the $N_{\omega p}\times2$ matrix with columns $\|T\|C_{\omega,p}$ and $\|\bm\Omega\cdot\nabla T\|F_1$ in the spectral inner product. Here $\|\bm\Omega\cdot\nabla T\|^2/\|T\|^2=\int_{\mathcal D}|\nabla T|^2\,\dd\bm x/(2\int_{\mathcal D}T^2\,\dd\bm x)$; for the linear profiles of (C) and (P), this ratio is 6. Table~\ref{tab:lr_diffusive} compares the prediction with full-order SVDs at $L_0=1$~mm, where $\|F_1\|/\|C_{\omega,p}\|=5.8\times10^{-4}$.

The second-order bulk correction is $\mathcal O(\mathrm{Kn}^2)\approx3\times10^{-7}$. Larger residual singular values, $\sigma_3/\sigma_1=3\times10^{-5}$--$4\times10^{-4}$, arise from wall layers and long-mean-free-path LA and TA phonons. A layer of amplitude and thickness $\mathcal O(\mathrm{Kn})$ contributes $\mathcal O(\mathrm{Kn}^{3/2})$ to the norm.

\begin{table}[!tb]
\centering
\caption{Ratio $\sigma_2/\sigma_1$ of the first two singular values at $L_0=1$~mm: first-order Chapman--Enskog solution~\eqref{eq:lr_CE} and full-order solution.}
\label{tab:lr_diffusive}
\linespread{1}\normalsize
\renewcommand{\arraystretch}{1.1}
\begin{tabular}{@{}lccc@{}}
\toprule
Case & $\|\bm\Omega\cdot\nabla T\|/\|T\|$ & Eq.~\eqref{eq:lr_CE} & SVD\\
\midrule
T & 5.31 & $2.13\times10^{-3}$ & $1.91\times10^{-3}$\\
C & 2.45 & $9.84\times10^{-4}$ & $9.81\times10^{-4}$\\
P & 2.45 & $9.82\times10^{-4}$ & $9.74\times10^{-4}$\\
H & 1.99 & $7.99\times10^{-4}$ & $7.93\times10^{-4}$\\
\bottomrule
\end{tabular}
\end{table}

\subsection{Rank estimates in the transitional regime}\label{app:transitional_rank}
At $L_0=1~\mu$m, $a_\CC$ ranges from $5.4\times10^{-2}$ to $6.9\times10^{2}$ for the 24 spectral points, so that neither expansion applies, and the rank is that of the family of exponentials $e^{-a_is}$. On $s\in(0,\infty)$ the Gram matrix of the functions $w_ie^{-a_is}$, $G_{ij}=w_iw_j/(a_i+a_j)$, satisfies the displacement equation $DG+GD=\bm w\bm w^\mathsf T$ with $D=\mathrm{diag}(a_i)$, and its singular values obey $\sigma_{1+k}(G)\le4\exp\left(-\pi^2k/\log(4R)\right)\sigma_1(G)$ with $R=a_{\max}/a_{\min}$~\cite{beckermann2017singular}. The singular values of the family therefore decay at least like $2\exp\left(-\pi^2k/(2\log4R)\right)$, i.e.\ by a factor 0.63 per mode for $R=1.3\times10^4$. The rate depends on the spectrum only through $\log R$, and the number of modes needed for a tolerance $\varepsilon$ grows like $\log R\,\log(1/\varepsilon)$, independently of $N_{\omega p}$. For the actual spectral points and weights and $s\in[0,1]$, the normalized singular values of the family are $1$, $0.43$, $0.14$, $6.9\times10^{-2}$, $2.7\times10^{-2}$ and $1.9\times10^{-2}$, compared with $1$, $0.32$, $6.0\times10^{-2}$, $1.9\times10^{-2}$, $1.2\times10^{-2}$ and $6.1\times10^{-3}$ for the full-order solution of case (C).

\section{Analysis of the PGD--GSIS iteration}\label{app:analysis}
We derive the limiting macroscopic representation, the enrichment error recursion and its Fourier form used in Sections~\ref{sec:AP} and~\ref{sec:fourier}.

\subsection{Macroscopic modes in the asymptotic limits}\label{app:macro_limits}
\paragraph{Diffusive limit} Write the separated solution as $I=M+G$, where $M=\sum_{r=1}^3X_rW_r=S/(\delta_\CC+v/\ell)$ is its macroscopic part, Eq.~\eqref{eq:macroPart}. Since $S/\delta_\CC=I_\CC^\eq$, $M=I_\CC^\eq+\mathcal O(\mathrm{Kn})$ for any $\mathcal W$. The remainder satisfies
\begin{equation}
\delta_\CC G+v\bm\Omega\cdot\nabla G=\frac{v}{\ell}M-v\bm\Omega\cdot\nabla M,
\label{eq:AP_Geq}
\end{equation}
so that, away from the walls,
\begin{equation}
G=\sum_{r=1}^3\frac{vW_r}{\delta_\CC}\left(\frac{X_r}{\ell}-\bm\Omega\cdot\nabla X_r\right)+\mathcal O(\mathrm{Kn}^2).
\label{eq:AP_G}
\end{equation}
The leading greedy correction is $\mathcal O(\mathrm{Kn})$ and has rank at most three. The third macroscopic mode already contributes to heat flux:
\[
\bm q_M=\frac12\spec{\frac{C_{\omega,p}\delta_\NN\xi v}{\delta_\CC+v/\ell}}\bm u,\qquad
\bm q=\bm q_M+\bm q_G,\qquad \bm q_G=\phs{v\bm\Omega G}.
\]
The coefficient of $\bm u$ tends to $A$ in the collision-dominated limit. The macroscopic and greedy parts therefore recover the Fourier flux together. Wall layers contribute $\mathcal O(\mathrm{Kn}^{3/2})$ to the norm (\ref{app:diffusive_svd}). Resetting the macroscopic modes after $\Delta\mathcal W$ leaves an inconsistency of $\mathcal O(\mathrm{Kn}\,\Delta\mathcal W)$ in the retained greedy part. Without this split, the retained equilibrium produces an $\mathcal O(\Delta\mathcal W)$ mismatch.

\paragraph{Hydrodynamic limit} With $\delta_\NN=\mathcal O(1/\mathrm{Kn}_\NN)$ and $\delta_\RR=\mathcal O(\mathrm{Kn}_\NN)$, both $\sigma_u$ and $\mu$ are $\mathcal O(\mathrm{Kn}_\NN)$ and $\ell_\mathrm{GK}=(\mu/\sigma_u)^{1/2}$ stays fixed. The synthetic equations reduce to $\nabla\cdot\bm u=0$ and $\sigma_u\bm u-\mu\nabla^2\bm u+A\nabla T_\NN=\bm 0$. The drifting equilibrium dominates, and Eq.~\eqref{eq:AP_G} holds with $\mathrm{Kn}=\mathrm{Kn}_\NN$. Drift exceeds the temperature contribution by $\mathcal O(1/\mathrm{Kn}_\NN)$, explaining the sensitivity to its representation. In the gray system, heat flux is itself a synthetic unknown~\cite{liu2026propergeneralizeddecompositionsynthetic}.

For slab (C) in the limit test, the internal temperature also becomes small. Its error relative to that field reaches 85\% at $s=10^2$; the main-text $e_T$ is instead normalized by the imposed difference $\Delta T$.

\paragraph{Ballistic limit} As $\delta_\CC\to0$, $M\to(\ell/v)S\to0$. A finite $\ell$ therefore avoids an order-one equilibrium that the greedy modes would have to cancel; we use $\ell=1$.

\subsection{Error recursion of the greedy enrichment}\label{app:enrichment_recursion}
Let $\mathcal K$ be the solution operator of Eq.~\eqref{eq:BTE_nondim} with the source~\eqref{eq:source} and homogeneous boundary data, so that the solution is $I=\mathcal K\mathcal W+I_b$, where $I_b$ is the response to the boundary data. Let $\mathcal M\mathcal W=S/(\delta_\CC+v/\ell)$ be the macroscopic part~\eqref{eq:macroPart}, $\mathcal P$ the map from a distribution to its kinetic moments~\eqref{eq:macro_nondim}, and $\mathcal R$ the linear part of the synthetic update, which maps a distribution to $\mathcal W^\star+\delta\mathcal W$ by Eqs.~\eqref{eq:macroModes}, \eqref{eq:HoTmoments} and~\eqref{eq:GSIS_increment} with $\varpi=1$. Source iteration and GSIS propagate the error of $\mathcal W$ by the operators $\mathsf A_\mathrm{SI}=\mathcal P\mathcal K$ and $\mathsf A_\mathrm{GSIS}=\mathcal R\mathcal K$, whose spectral radii are $\rho_\mathrm{SI}$ and $\rho_\mathrm{GSIS}$. With one synthetic update per enrichment step, the new greedy pair of step $j$ approximates the part of the frozen-source solution that is not yet represented,
\begin{equation}
D_j=\mathcal K\mathcal W_{j-1}+I_b-I^{(j-1)},
\end{equation}
where $\mathcal W_{j-1}$ and $I^{(j-1)}$ are the source and the separated solution, including the reset macroscopic modes, after step $j-1$. Let $\tau_j$ denote the part of $D_j$ that the new pair leaves. Since the solution $I$ satisfies $I=\mathcal K\mathcal W+I_b$ and is a fixed point of the synthetic update, the errors $\bm e_j=\mathcal W_j-\mathcal W$ satisfy
\begin{subequations}\label{eq:F_rec}
\begin{align}
\bm e_j&=\mathsf A_\mathrm{GSIS}\,\bm e_{j-1}-\mathcal R\tau_j,\label{eq:F_e}\\
D_{j+1}&=\tau_j+\mathcal N\left(\bm e_j-\bm e_{j-1}\right),\qquad \mathcal N=\mathcal K-\mathcal M,\label{eq:F_D}\\
I^{(j)}-I&=\mathcal N\bm e_{j-1}+\mathcal M\bm e_j-\tau_j.\label{eq:F_I}
\end{align}
\end{subequations}
The remainder $\tau_j$ collects the error of constructing the new pair. Setting $\tau_j=0$ recovers a full-order GSIS step. Equation~\eqref{eq:F_D} shows that enrichment must also represent the source response $\mathcal N\Delta\mathcal W$. Macroscopic modes reduce this response from $\mathcal K\Delta\mathcal W$ to the non-equilibrium response, with $\|\mathcal N\Delta\mathcal W\|=\mathcal O(\mathrm{Kn})\|\mathcal K\Delta\mathcal W\|$ in the diffusive limit.

\subsection{Fourier representation of the iteration}\label{app:fourier_operators}
For a periodic problem and a single Fourier mode $\exp(\mathrm i\zeta x)$, where $\zeta=kL_0$ is the dimensionless and $k$ the physical wavenumber, the solution is driven by a heat source $C_{\omega,p}Q\exp(\mathrm i\zeta x)/(2\pi)$ added to the right-hand side of Eq.~\eqref{eq:BTE_nondim}. Then $\mathcal K$ is multiplication by $(\delta_\CC+\mathrm i\zeta v\cos\theta)^{-1}$ after Eq.~\eqref{eq:source}, and $\mathsf A_\mathrm{SI}$ and $\mathsf A_\mathrm{GSIS}$ are $4\times4$ matrices, obtained from Eq.~\eqref{eq:macro_nondim} and from Eq.~\eqref{eq:GSIS_increment} with $\nabla$ replaced by $\mathrm i\zeta\bm e_x$. Since the problem is invariant under $(\zeta,\delta_\RR,\delta_\NN)\to(a\zeta,a\delta_\RR,a\delta_\NN)$, their eigenvalues depend on $k$ but not on $L_0$. The separated quantities depend on $x$ only through the factor $\exp(\mathrm i\zeta x)$, so that a pair reduces to $X(\theta)W(\omega,p)$ with complex $X$; for the idealized Algorithm~\ref{alg:PGD_algorithm} it is the best rank-one approximation of $D_j$ in the norm of Section~\ref{sec:setup}.

\section{Phonon properties of graphene}\label{app:graphene}
The phonon dispersion and scattering rates are those of Guo and Wang~\cite{guo2017heat} and Luo et al.~\cite{luo2019direct}. Three acoustic branches are included: the LA and TA branches with linear dispersion $\omega=c_pk$ ($c_\mathrm{LA}=21.3$~km/s, $c_\mathrm{TA}=13.6$~km/s), and the ZA branch with quadratic dispersion $\omega=c_\mathrm{ZA}k^2$ ($c_\mathrm{ZA}=6.2\times10^{-7}$~m$^2$/s), all truncated at $k_\mathrm{max}=1.5\times10^{10}$~m$^{-1}$. The group velocity is $v=\dd\omega/\dd k$ and the density of states is $D(\omega,p)=k/(2\pi v)$. The resistive scattering rate combines Umklapp and isotope scattering by Matthiessen's rule, $\tau_\RR^{-1}=\tau_\mathrm{U}^{-1}+\tau_\mathrm{I}^{-1}$, with
\begin{equation}
\frac{1}{\tau_\mathrm{U}}=\frac{\hbar\gamma_p^2T_0}{\bar M\Theta_pv^2}\,\omega^2\exp\left(-\frac{\Theta_p}{3T_0}\right),\qquad
\frac{1}{\tau_\mathrm{I}}=f_p\,\Gamma S_\mathrm{a}\,\omega^2D(\omega,p),
\label{eq:tauR}
\end{equation}
where $f_\mathrm{LA}=f_\mathrm{TA}=\pi/4$ and $f_\mathrm{ZA}=\pi/2$, and the normal scattering rate is
\begin{equation}
\frac{1}{\tau_\NN}=\left(\frac{k_\mathrm{B}T_0}{\hbar}\right)^3\frac{\hbar\gamma_p^2V_\mathrm{a}^{2/3}}{\bar Mv^4}\,\omega .
\label{eq:tauN}
\end{equation}
The Gr\"uneisen parameters are $\gamma_\mathrm{LA}=2$, $\gamma_\mathrm{TA}=2/3$ and $\gamma_\mathrm{ZA}=-1.5$, and the Debye temperatures of the branches are $\Theta_\mathrm{LA}=1826.39$~K, $\Theta_\mathrm{TA}=1126.18$~K and $\Theta_\mathrm{ZA}=623.62$~K. For the natural abundance $c=1.1\%$ of $^{13}$C, the average atomic mass is $\bar M=(12+c)\,m_\mathrm{u}$, with $m_\mathrm{u}$ the atomic mass unit, and the mass-variance parameter is $\Gamma=c(1-c)/(12+c)^2$; $S_\mathrm{a}=2.62\times10^{-20}$~m$^2$ is the area and $V_\mathrm{a}=8.77\times10^{-30}$~m$^3$ the volume per carbon atom. The collision frequencies of Eq.~\eqref{eq:BTE_nondim} are $\delta_{\RR,\NN}=L_0/(V_0\tau_{\RR,\NN})$.

With the quadratic ZA dispersion, the normal-scattering rate of the ZA branch diverges at low frequency ($\tau_\NN^{-1}\propto\omega^{-1}$, $\xi\propto\omega^{-1/2}$), so that the spectral moments $C_\NN$ and $C_\xi$ grow without bound as $N_\omega$ increases; refining the frequency grid from $N_\omega=8$ to 16 and 32 changes the temperature and the heat flux only marginally. The regularized ZA dispersion $\omega=c_\mathrm{ZA}k^2[1+(k_c/k)^2]^{1/4}$ of~\cite{luo2019direct}, with $k_c=0.2\pi/a=2.55\times10^{9}$~m$^{-1}$ and the lattice constant $a=0.246$~nm, behaves as $\omega\propto k^{3/2}$ for $k\ll k_c$, keeps $C_\NN$ and $C_\xi$ finite, so that the spectral discretization converges, and gives very similar temperature and heat-flux fields; for this model the wave number of each branch is discretized by $N_\omega$ Gauss--Legendre points on $[0,k_\mathrm{max}]$.

\section*{Funding}
This research received no specific funding.

\section*{Data availability}
The data supporting the findings of this study are available from the corresponding author upon request.

\section*{Declaration of competing interest}
The authors declare no competing interests.

\section*{Declaration of generative AI and AI-assisted technologies in the writing process}
During the preparation of this work, the authors used OpenAI Codex in order to polish the language and check theoretical derivations, mathematical formulas, and notation for potential errors. After using this tool, the authors reviewed and edited the content as needed and take full responsibility for the content of the publication.

\bibliographystyle{elsarticle-num}
\bibliography{ref}

@article{CHEN2012535,
title = {Nanostructured thermoelectric materials: Current research and future challenge},
journal = {Progress in Natural Science: Materials International},
volume = {22},
number = {6},
pages = {535--549},
year = {2012},
issn = {1002-0071},
author = {Zhi-Gang Chen and Guang Han and Lei Yang and Lina Cheng and Jin Zou}
}

@article{zebarjadi2012perspectives,
  title={Perspectives on thermoelectrics: from fundamentals to device applications},
  author={Zebarjadi, Mona and Esfarjani, Keivan and Dresselhaus, MS and Ren, ZF and Chen, Gang},
  journal={Energy \& Environmental Science},
  volume={5},
  number={1},
  pages={5147--5162},
  year={2012},
  publisher={Royal Society of Chemistry}
}

@article{pop2006heat,
  title={Heat generation and transport in nanometer-scale transistors},
  author={Pop, Eric and Sinha, Sanjiv and Goodson, Kenneth E},
  journal={Proceedings of the IEEE},
  volume={94},
  number={8},
  pages={1587--1601},
  year={2006},
  publisher={IEEE}
}

@article{moore2014emerging,
  title={Emerging challenges and materials for thermal management of electronics},
  author={Moore, Arden L and Shi, Li},
  journal={Materials today},
  volume={17},
  number={4},
  pages={163--174},
  year={2014},
  publisher={Elsevier}
}

@article{guo2015phonon,
  title={Phonon hydrodynamics and its applications in nanoscale heat transport},
  author={Guo, Yangyu and Wang, Moran},
  journal={Physics Reports},
  volume={595},
  pages={1--44},
  year={2015},
  publisher={Elsevier}
}

@article{zou2001phonon,
  title={Phonon heat conduction in a semiconductor nanowire},
  author={Zou, Jie and Balandin, Alexander},
  journal={Journal of Applied Physics},
  volume={89},
  number={5},
  pages={2932--2938},
  year={2001},
  publisher={American Institute of Physics}
}

@article{li2022physics,
  title={Physics-informed deep learning for solving phonon {B}oltzmann transport equation with large temperature non-equilibrium},
  author={Li, Ruiyang and Wang, Jian-Xun and Lee, Eungkyu and Luo, Tengfei},
  journal={npj Computational Materials},
  volume={8},
  number={1},
  pages={29},
  year={2022},
  publisher={Nature Publishing Group UK London}
}

@article{chinesta2011overview,
  title={An overview of the proper generalized decomposition with applications in computational rheology},
  author={Chinesta, Francisco and Ammar, Amine and Leygue, Adrien and Keunings, Roland},
  journal={Journal of Non-Newtonian Fluid Mechanics},
  volume={166},
  number={11},
  pages={578--592},
  year={2011},
  publisher={Elsevier}
}

@book{chinesta2013proper,
  title={The proper generalized decomposition for advanced numerical simulations: a primer},
  author={Chinesta, Francisco and Keunings, Roland and Leygue, Adrien},
  year={2013},
  publisher={Springer Science \& Business Media}
}

@article{su2025reduced,
  title={Reduced-order solution for rarefied gas flow by {P}roper {G}eneralised {D}ecomposition},
  author={Su, Wei and Zou, Xi},
  journal={arXiv preprint arXiv:2505.19555},
  year={2025}
}

@article{peng2022reduced,
  title={A reduced basis method for radiative transfer equation},
  author={Peng, Zhichao and Chen, Yanlai and Cheng, Yingda and Li, Fengyan},
  journal={Journal of Scientific Computing},
  volume={91},
  number={1},
  pages={5},
  year={2022},
  publisher={Springer}
}

@article{chen2021non,
  title={Non-{F}ourier phonon heat conduction at the microscale and nanoscale},
  author={Chen, Gang},
  journal={Nature Reviews Physics},
  volume={3},
  number={8},
  pages={555--569},
  year={2021},
  publisher={Nature Publishing Group UK London}
}

@article{liu2025unified,
  title={Unified gas-kinetic wave-particle method for multi-scale phonon transport},
  author={Liu, Hongyu and Yang, Xiaojian and Zhang, Chuang and Ji, Xing and Xu, Kun},
  journal={arXiv preprint arXiv:2505.09297},
  year={2025}
}

@article{zhang2019discrete,
  title={Discrete unified gas kinetic scheme for multiscale heat transfer with arbitrary temperature difference},
  author={Zhang, Chuang and Guo, Zhaoli},
  journal={International Journal of Heat and Mass Transfer},
  volume={134},
  pages={1127--1136},
  year={2019},
  publisher={Elsevier}
}

@article{luo2017discrete,
  title={A discrete unified gas kinetic scheme for phonon {B}oltzmann transport equation accounting for phonon dispersion and polarization},
  author={Luo, Xiao-Ping and Yi, Hong-Liang},
  journal={International Journal of Heat and Mass Transfer},
  volume={114},
  pages={970--980},
  year={2017},
  publisher={Elsevier}
}

@article{liu2022fast,
  title={A fast-converging scheme for the phonon {B}oltzmann equation with dual relaxation times},
  author={Liu, Jia and Zhang, Chuang and Yuan, Haizhuan and Su, Wei and Wu, Lei},
  journal={Journal of Computational Physics},
  volume={467},
  pages={111436},
  year={2022},
  publisher={Elsevier}
}

@article{courard2016integration,
  title={Integration of {PGD}-virtual charts into an engineering design process},
  author={Courard, Amaury and N{\'e}ron, David and Ladev{\`e}ze, Pierre and Ballere, Ludovic},
  journal={Computational Mechanics},
  volume={57},
  number={4},
  pages={637--651},
  year={2016},
  publisher={Springer}
}

@article{sevilla2020solution,
  title={Solution of geometrically parametrised problems within a {CAD} environment via model order reduction},
  author={Sevilla, Ruben and Zlotnik, Sergio and Huerta, Antonio},
  journal={Computer methods in applied mechanics and engineering},
  volume={358},
  pages={112631},
  year={2020},
  publisher={Elsevier}
}

@article{nadal2015real,
  title={Real time parameter identification and solution reconstruction from experimental data using the proper generalized decomposition},
  author={Nadal, Enrique and Chinesta, Francisco and D{\'\i}ez, Pedro and Fuenmayor, FJ and Denia, FD},
  journal={Computer Methods in Applied Mechanics and Engineering},
  volume={296},
  pages={113--128},
  year={2015},
  publisher={Elsevier}
}

@article{zou2018nonintrusive,
  title={A nonintrusive proper generalized decomposition scheme with application in biomechanics},
  author={Zou, Xi and Conti, Michele and D{\'\i}ez, Pedro and Auricchio, Ferdinando},
  journal={International Journal for Numerical Methods in Engineering},
  volume={113},
  number={2},
  pages={230--251},
  year={2018},
  publisher={Wiley Online Library}
}

@article{garcia2018algebraic,
  title={Algebraic and parametric solvers for the power flow problem: towards real-time and accuracy-guaranteed simulation of electric systems},
  author={Garc{\'\i}a-Blanco, Raquel and D{\'\i}ez, Pedro and Borzacchiello, Domenico and Chinesta, Francisco},
  journal={Archives of Computational Methods in Engineering},
  volume={25},
  number={4},
  pages={1003--1026},
  year={2018},
  publisher={Springer}
}

@article{tsiolakis2022parametric,
  title={Parametric solutions of turbulent incompressible flows in {OpenFOAM} via the proper generalised decomposition},
  author={Tsiolakis, Vasileios and Giacomini, Matteo and Sevilla, Ruben and Othmer, Carsten and Huerta, Antonio},
  journal={Journal of Computational Physics},
  volume={449},
  pages={110802},
  year={2022},
  publisher={Elsevier}
}

@article{dominesey2023reduced,
  title={Reduced-order modeling of neutron transport eigenvalue problems separated in energy by {P}roper {G}eneralized {D}ecomposition},
  author={Dominesey, Kurt A and Ji, Wei},
  journal={Journal of Computational Physics},
  volume={486},
  pages={112137},
  year={2023},
  publisher={Elsevier}
}

@article{einkemmer2018low,
  title={A low-rank projector-splitting integrator for the {V}lasov--{P}oisson equation},
  author={Einkemmer, Lukas and Lubich, Christian},
  journal={SIAM Journal on Scientific Computing},
  volume={40},
  number={5},
  pages={B1330--B1360},
  year={2018},
  publisher={SIAM}
}

@article{peng2020low,
  title={A low-rank method for two-dimensional time-dependent radiation transport calculations},
  author={Peng, Zhuogang and McClarren, Ryan G and Frank, Martin},
  journal={Journal of Computational Physics},
  volume={421},
  pages={109735},
  year={2020},
  publisher={Elsevier}
}

@article{hu2022adaptive,
  title={An adaptive dynamical low rank method for the nonlinear {B}oltzmann equation},
  author={Hu, Jingwei and Wang, Yubo},
  journal={Journal of Scientific Computing},
  volume={92},
  number={2},
  pages={75},
  year={2022},
  publisher={Springer}
}

@article{callaway1959model,
  title={Model for lattice thermal conductivity at low temperatures},
  author={Callaway, Joseph},
  journal={Physical Review},
  volume={113},
  number={4},
  pages={1046--1051},
  year={1959},
  publisher={APS}
}

@article{guyer1966solution,
  title={Solution of the linearized phonon {B}oltzmann equation},
  author={Guyer, R. A. and Krumhansl, J. A.},
  journal={Physical Review},
  volume={148},
  number={2},
  pages={766--778},
  year={1966},
  publisher={APS}
}

@article{mazumder2001monte,
  title={Monte {C}arlo study of phonon transport in solid thin films including dispersion and polarization},
  author={Mazumder, Sandip and Majumdar, Arunava},
  journal={Journal of Heat Transfer},
  volume={123},
  number={4},
  pages={749--759},
  year={2001}
}

@article{peraud2011efficient,
  title={Efficient simulation of multidimensional phonon transport using energy-based variance-reduced {M}onte {C}arlo formulations},
  author={P{\'e}raud, Jean-Philippe M. and Hadjiconstantinou, Nicolas G.},
  journal={Physical Review B},
  volume={84},
  number={20},
  pages={205331},
  year={2011},
  publisher={APS}
}

@article{su2020fast,
  title={Fast convergence and asymptotic preserving of the general synthetic iterative scheme},
  author={Su, Wei and Zhu, Lianhua and Wu, Lei},
  journal={SIAM Journal on Scientific Computing},
  volume={42},
  number={6},
  pages={B1517--B1540},
  year={2020},
}

@article{nouy2010priori,
  title={A priori model reduction through {P}roper {G}eneralized {D}ecomposition for solving time-dependent partial differential equations},
  author={Nouy, Anthony},
  journal={Computer Methods in Applied Mechanics and Engineering},
  volume={199},
  number={23-24},
  pages={1603--1626},
  year={2010},
  publisher={Elsevier}
}

@article{ammar2006new,
  title={A new family of solvers for some classes of multidimensional partial differential equations encountered in kinetic theory modeling of complex fluids},
  author={Ammar, Amine and Mokdad, B{\'e}chir and Chinesta, Francisco and Keunings, Roland},
  journal={Journal of Non-Newtonian Fluid Mechanics},
  volume={139},
  number={3},
  pages={153--176},
  year={2006},
  publisher={Elsevier}
}

@article{cockburn2009unified,
  title={Unified hybridization of discontinuous {G}alerkin, mixed, and continuous {G}alerkin methods for second order elliptic problems},
  author={Cockburn, Bernardo and Gopalakrishnan, Jay and Lazarov, Raytcho},
  journal={SIAM Journal on Numerical Analysis},
  volume={47},
  number={2},
  pages={1319--1365},
  year={2009},
  publisher={SIAM}
}

@article{guo2017heat,
  title={Heat transport in two-dimensional materials by directly solving the phonon {B}oltzmann equation under {C}allaway's dual relaxation model},
  author={Guo, Yangyu and Wang, Moran},
  journal={Physical Review B},
  volume={96},
  number={13},
  pages={134312},
  year={2017},
}

@article{luo2019direct,
  title={Direct simulation of second sound in graphene by solving the phonon {B}oltzmann equation via a multiscale scheme},
  author={Luo, Xiao-Ping and Guo, Yang-Yu and Wang, Mo-Ran and Yi, Hong-Liang},
  journal={Physical Review B},
  volume={100},
  pages={155401},
  year={2019},
}

@article{shen2026synthetic,
  title={A synthetic iterative scheme for non-gray phonon {B}oltzmann transport equation with dual relaxation times},
  author={Shen, Dingtao and Liu, Jia and Su, Wei},
  journal={arXiv preprint arXiv:2608.28101},
  year={2026}
}

@article{beckermann2017singular,
title = {On the singular values of matrices with displacement structure},
journal = {SIAM Journal on Matrix Analysis and Applications},
volume = {38},
pages = {1227--1248},
year = {2017},
author = {Bernhard Beckermann and Alex Townsend}
}

@article{guermond2010asymptotic,
title = {Asymptotic analysis of upwind discontinuous {G}alerkin approximation of the radiative transport equation in the diffusive limit},
journal = {SIAM Journal on Numerical Analysis},
volume = {48},
number = {1},
pages = {53--78},
year = {2010},
author = {Jean-Luc Guermond and Guido Kanschat}
}

@article{zeng2026general,
  title={A general synthetic iterative scheme with high-order spatial discretization for rarefied gas mixture flows},
  author={Zeng, Jianan and Su, Wei},
  journal={arXiv preprint arXiv:2610.04880},
  year={2026}
}

@article{LIU2026128510,
title = {General synthetic iterative scheme for fast solving coupled electron–phonon Boltzmann equations},
journal = {International Journal of Heat and Mass Transfer},
volume = {260},
pages = {128510},
year = {2026},
issn = {0017-9310},
author = {Jia Liu and Xing Xiang and Yanguang Zhou and Wei Su},
}

@article{liu2026propergeneralizeddecompositionsynthetic,
  title={Proper generalized decomposition with synthetic preconditioning for multiscale parametric phonon transport},
  author={Liu, Jia and Su, Wei},
  journal={arXiv preprint arXiv:2610.27880},
  year={2026}
}

@article{sirovich1987turbulence,
  title={Turbulence and the dynamics of coherent structures. {I}. {C}oherent structures},
  author={Sirovich, Lawrence},
  journal={Quarterly of Applied Mathematics},
  volume={45},
  number={3},
  pages={561--571},
  year={1987}
}

@article{berkooz1993proper,
  title={The proper orthogonal decomposition in the analysis of turbulent flows},
  author={Berkooz, Gal and Holmes, Philip and Lumley, John L},
  journal={Annual Review of Fluid Mechanics},
  volume={25},
  number={1},
  pages={539--575},
  year={1993}
}

@article{buchan2015pod,
  title={A {POD} reduced order model for resolving angular direction in neutron/photon transport problems},
  author={Buchan, A G and Calloo, A A and Goffin, M G and Dargaville, S and Fang, F and Pain, C C and Navon, I M},
  journal={Journal of Computational Physics},
  volume={296},
  pages={138--157},
  year={2015}
}

@article{koch2007dynamical,
  title={Dynamical low-rank approximation},
  author={Koch, Othmar and Lubich, Christian},
  journal={SIAM Journal on Matrix Analysis and Applications},
  volume={29},
  number={2},
  pages={434--454},
  year={2007}
}

@article{lubich2014projector,
  title={A projector-splitting integrator for dynamical low-rank approximation},
  author={Lubich, Christian and Oseledets, Ivan V},
  journal={BIT Numerical Mathematics},
  volume={54},
  number={1},
  pages={171--188},
  year={2014}
}

@article{ceruti2022unconventional,
  title={An unconventional robust integrator for dynamical low-rank approximation},
  author={Ceruti, Gianluca and Lubich, Christian},
  journal={BIT Numerical Mathematics},
  volume={62},
  number={1},
  pages={23--44},
  year={2022}
}

@article{einkemmer2021asymptotic,
  title={An asymptotic-preserving dynamical low-rank method for the multi-scale multi-dimensional linear transport equation},
  author={Einkemmer, Lukas and Hu, Jingwei and Wang, Yubo},
  journal={Journal of Computational Physics},
  volume={439},
  pages={110353},
  year={2021}
}

@article{einkemmer2025review,
  title={A review of low-rank methods for time-dependent kinetic simulations},
  author={Einkemmer, Lukas and Kormann, Katharina and Kusch, Jonas and McClarren, Ryan G and Qiu, Jing-Mei},
  journal={Journal of Computational Physics},
  volume={538},
  pages={114191},
  year={2025}
}

@article{xu2010unified,
  title={A unified gas-kinetic scheme for continuum and rarefied flows},
  author={Xu, Kun and Huang, Juan-Chen},
  journal={Journal of Computational Physics},
  volume={229},
  number={20},
  pages={7747--7764},
  year={2010}
}

@article{guo2013dugks,
  title={Discrete unified gas kinetic scheme for all {Knudsen} number flows: Low-speed isothermal case},
  author={Guo, Zhaoli and Xu, Kun and Wang, Ruijie},
  journal={Physical Review E},
  volume={88},
  number={3},
  pages={033305},
  year={2013}
}

\end{document}